\documentclass[a4paper,11pt]{article}
\usepackage{jheppub}
\usepackage{amsmath,amssymb,amsthm,mathtools,bm}
\usepackage{booktabs,array}
\usepackage{microtype}
\usepackage{graphicx}
\usepackage{enumitem}
\hypersetup{colorlinks=true,linkcolor=blue,citecolor=blue,urlcolor=blue,
  pdftitle={The Clock Remembers What the Horizon Forgets: Displacement Memory of Two Nearly-AdS2 Black Holes},
  pdfauthor={Ali Vahedi},pdfsubject={},pdfkeywords={},pdfcreator={},pdfproducer={}}

\newcommand{\OO}{\mathcal O}
\newcommand{\dd}{\mathrm d}
\newcommand{\Sch}{\operatorname{Sch}}
\newcommand{\sgn}{\operatorname{sgn}}
\newcommand{\CS}{C_{\rm Sch}}
\newtheorem{claim}{Result}

\title{\boldmath The Clock Remembers What the Horizon Forgets:\\
Displacement Memory of\\ Two Nearly-AdS$_2$ Black Holes}
\author{Ali Vahedi}
\affiliation{Department of Physics, Kharazmi University, Tehran, Iran}
\emailAdd{vahedi@khu.ac.ir}

\abstract{Gravitational memory is the permanent offset that a burst of radiation leaves on distant clocks and rulers, even though spacetime returns to its original state. We ask whether a nearly-AdS$_2$ black hole can keep such a record. We couple two SYK systems with independent disorder by a bilinear link that is switched on and later off. The bulk dual is two disconnected Jackiw--Teitelboim black holes whose matter fields are joined only at their boundaries, by a time-dependent double-trace condition. The work done by the link is shared between the horizons and a cloud of correlated fermion pairs bound to the boundary. For a free bulk fermion of any dimension $0<\Delta<\tfrac12$ we prove that the heat it carries across the horizon is the cloud's energy density at the bifurcation point divided by $2\Delta$, the dimension of the link. At $\Delta=\tfrac14$ this is a fraction $\Gamma(\tfrac34)^4/\pi\simeq0.72$ of the Clausius heat; the rest is a static dressing of the horizon by the cloud, and a slow opening conserves the generalized entropy. Two protocols that do equal work leave identical black holes, yet their boundary clocks end up shifted relative to each other. The shift grows linearly with the time the link stays open, with coefficient $\ln(\beta J)+c_0-1$: a push on the boundary particle minus a Clausius heat, and the clock responds causally within the thermal time $\beta/2\pi$. Large-$N$ equilibrium solutions confirm the underlying heating ratio to a few percent, and real-time Kadanoff--Baym solutions at $\beta J=10$ and $50$ confirm the clock relation and show the shift freezing once the link is off. The same protocols leave a frozen difference of about $10\%$ in the R\'enyi-2 mutual information. A strong link opens a gap $\propto g^2/J$ without a phase transition and without a Maldacena--Qi wormhole.}


\begin{document}
\maketitle
\flushbottom

\section{Introduction}

Gravity remembers. A burst of gravitational radiation that passes a ring of free observers leaves them permanently displaced~\cite{ZeldovichPolnarev,BraginskyThorne,Christodoulou}, even though the geometry before and after the burst is the same. In asymptotically flat gravity this displacement memory is the vacuum transition generated by a supertranslation~\cite{StromingerZhiboedov,Strominger,PasterskiStromingerZhiboedov,HawkingPerryStrominger}, and memory effects of this kind have been studied in higher dimensions as well~\cite{HollandsIshibashiWald}. No local measurement made after the burst reveals it. It shows up only when observers compare their clocks or rulers with their own earlier readings.

Nearly-AdS$_2$ gravity is the simplest setting in which to ask whether a holographic analogue exists. Jackiw--Teitelboim (JT) gravity~\cite{Teitelboim,Jackiw} has no propagating gravitons. Its only gravitational degree of freedom is the shape of the boundary curve, the \emph{boundary particle}, whose dynamics is the Schwarzian theory~\cite{AlmheiriPolchinski,MSY,Jensen,EMV,KitaevSuh}; see~\cite{MertensTuriaci} for a review. The boundary particle is the asymptotic observer of AdS$_2$, and its Rindler time is its clock. The dual boundary theory, the low-temperature SYK model~\cite{SachdevYe,KitaevSYK,MaldacenaStanford}, is solvable at large $N$ both in and out of equilibrium. So we can ask: can a transient process leave an AdS$_2$ black hole exactly as it found it while permanently resetting its boundary clock? And if so, can the record be computed from the boundary?

To pose the question one needs a source of energy that can be switched on and off, and the most natural one is a second black hole. Two SYK systems coupled by a bilinear are the boundary theory of the eternal traversable wormhole~\cite{MaldacenaQi}. That construction relies on the two copies sharing their disorder and starting near the thermofield double. Then $\langle\chi^L\chi^R\rangle\neq0$ already at zero coupling, the link couples the two Schwarzian modes at first order, and the two boundaries belong to one connected spacetime. Time-dependent versions with shared disorder have been used to study traversability and teleportation~\cite{LenskyQi,GaoJafferis}, to prepare thermofield-double states~\cite{Schuster}, and under periodic driving~\cite{Berenguer,DrivenCSYK}. A second line of work couples an SYK black hole to a large bath as a model of evaporation~\cite{ChenZhaiZhang,Zhang2019,AMS}. Almheiri, Milekhin and Swingle derived the energy flux and a positivity bound equivalent to the bulk null energy condition~\cite{AMS}. Maldacena and Milekhin formed the wormhole by cooling into a bath~\cite{MaldacenaMilekhin}. Akhtar and Qi recently followed the geometry and the R\'enyi-2 mutual information after coupling a two-sided black hole to a colder bath~\cite{AkhtarQi}. Related work has studied two gravitating JT black holes exchanging radiation~\cite{AndersonParrikarSoni}, heat transport after a coupling is switched on~\cite{LNS}, exact large-$q$ quench dynamics~\cite{Louw}, time-dependent JT solutions with quenched matter~\cite{TDNAdS2}, and horizon formation with a driven boundary~\cite{Adachi}. In equilibrium, copies with imperfectly correlated disorder lose their Hawking--Page-like transition~\cite{NosakaNumasawa}, and dots with independent disorder develop a coherence scale $t^2/J$~\cite{SongJianBalents}.

Between these two lines lies a case that has not been studied in the bulk: two equal, gravitating black holes with \emph{independent} disorder, prepared in a product of thermal states and joined by a link that is switched on and off. In a companion paper~\cite{Vahedi2026SYK} we analysed this system on the boundary. The cross-correlation is an undressed product of the two propagators, the link has dimension $\tfrac12$ and a logarithmic susceptibility, and in exact dynamics at $N\le12$ the entanglement entropy, $\langle\OO\rangle$ and a scrambling diagnostic were nearly independent, at fixed work, of how the link was opened. We did not propose a bulk description there.

This setting is well suited to the memory question. Both sides gravitate, and all the energy is work done by the link, so two protocols can be tuned to do exactly the same work and leave identical black holes. Any remaining difference between them is then a memory. The setting also raises questions of its own:
\begin{enumerate}[label=(\roman*),leftmargin=*]
\item What is the bulk dual of a time-dependent link between independently disordered systems? A double-trace coupling of two holographic theories joins their spacetimes only through their boundaries~\cite{AharonyClarkKarch,Kiritsis,Geng,KarchYoussef}, and two JT spacetimes have been glued in this way in a static setting~\cite{DasDinda}. Here the coupling depends on time and the dilaton is dynamical.
\item Where does the work go? Into the horizons, into matter outside them, or both, and how does the gravitational field account for each share?
\item At equal work, do the boundary clocks remember the protocol? If so, how large is the record and what sets its coefficient?
\item Is there an analogous memory in the correlations between the two universes?
\item Does a strong link induce a wormhole?
\end{enumerate}

\paragraph{What is new.} The setting itself is new in two respects. Unlike the eternal traversable wormhole and its driven, teleportation and cooling variants~\cite{MaldacenaQi,GaoJafferisWall,GaoJafferis,MaldacenaMilekhin,LenskyQi}, the two systems share no disorder and start in a product state, so the bulk is two disconnected spacetimes and the link acts only through a boundary condition. Unlike system--bath models~\cite{ChenZhaiZhang,Zhang2019,AMS,AkhtarQi}, both sides gravitate and receive the same work, so two protocols can be compared at equal work and end with identical black holes. Within this setting our main results are:
\begin{enumerate}[label=(\alph*),leftmargin=*,itemsep=1pt]
\item \emph{A bulk dual and an exact energy budget.} Two disconnected JT black holes whose matter obeys the cross-universe double-trace condition~\eqref{eq:bc}; the propagator that crosses the junction, Eq.~\eqref{eq:cross}, runs only through the boundary, and an exact flux identity, Eq.~\eqref{eq:fluxid}, fixes the work (Secs.~\ref{sec:bulk}--\ref{sec:flux}).
\item \emph{Where the heat goes, in closed form.} The work is shared between the horizons and a bound cloud, Eqs.~\eqref{eq:HLeq}--\eqref{eq:share}. In JT gravity with a free $\Delta=\tfrac14$ fermion, a fraction $\Gamma(\tfrac34)^4/\pi$ of the Clausius heat crosses the horizon as matter and the rest is a static dilaton dressing that no flux carries, so a slow opening conserves the generalized entropy, Eqs.~\eqref{eq:Sgen} and~\eqref{eq:dressclosed} (Secs.~\ref{sec:cloud}--\ref{sec:heat}). For free matter of any dimension $0<\Delta<\tfrac12$ the same split obeys the exact law $X=\varepsilon_h/\Delta_\OO$: the infalling heat is fixed by the cloud's energy density at the bifurcation point alone, Eq.~\eqref{eq:XDclosed}. We regard this as the main structural result of the paper.
\item \emph{A displacement memory of the boundary clocks.} At equal work the clocks shift by $\Theta_A-\Theta_B=2\pi\,\delta T_{\rm ad}[\ln(\beta J)+c_0-1]L$, Eq.~\eqref{eq:equalW}. The coefficient is a push minus a Clausius heat, Eq.~\eqref{eq:pushheat}, and the Schwarzian predicts a causal clock response with time $\beta/2\pi$ (Sec.~\ref{sec:particle}).
\item \emph{Real-time tests.} Kadanoff--Baym solutions at $\beta J=10$ and $50$ confirm that plateau clocks run at their equilibrium rates, that the memory freezes once the link is off, and that it grows linearly with the plateau length (Sec.~\ref{sec:kb}).
\item \emph{An entanglement memory.} A closed-form kernel, Eq.~\eqref{eq:rclosed}, gives $9$--$12\%$ more R\'enyi-2 mutual information for a ramped opening than a sudden one at equal work, frozen exactly after closing (Sec.~\ref{sec:renyi}).
\end{enumerate}
At strong coupling we confirm that the junction flows, without a phase transition, to the known gapped phase of the Kourkoulou--Maldacena model rather than to a Maldacena--Qi wormhole (Sec.~\ref{sec:gap}).
The memory does not decay, which distinguishes it from the quench memory of SYK, which relaxes at the Lyapunov rate~\cite{LoyLouw}, and from the free-fermion infrared Bogoliubov effect of~\cite{VahediShutter}.

\paragraph{What holography adds.} Any thermalizing system records $\int T\,\dd t$ in a correlator whose decay rate depends on temperature, so the existence of a clock record is not by itself holographic. Holography supplies its size and its meaning: the sudden-to-adiabatic heating ratio, its split into a push and a Clausius heat, the conformal slope of the readout, and a geometric picture of where the energy goes. In JT gravity the global $SL(2,\mathbb R)$ is a gauge redundancy~\cite{LinMaldacenaZhao}, so a time translation of one boundary trajectory is not observable. What is observable is the relative shift between the trajectory before and after the protocol, which changes the renormalized geodesic distance probed by a correlator that straddles the protocol. This shift plays the role of a supertranslation in flat-space memory, with one difference: a flat-space burst leaves an offset fixed by its total flux, whereas the shift here grows linearly with the time the link stays open at fixed total work. It is closer to an accumulated clock-rate (redshift) delay than to a transition between vacua. The memory is classical, invisible to one-time expectation values of observables linear in the state, and makes no claim about recovering information from the horizon.

\paragraph{Organization.} The paper follows one chain of argument, from the work done by the link to the record it leaves. Section~\ref{sec:setup} collects the boundary facts that any bulk description must reproduce, and Sections~\ref{sec:bulk} and~\ref{sec:cross} build the bulk dual and the propagator that crosses the junction. We then follow the energy. Section~\ref{sec:flux} fixes how much enters each universe through an exact flux identity, Section~\ref{sec:cloud} finds where it settles, in the horizon and in a bound cloud, and Section~\ref{sec:heat} shows which part of the heat crosses the horizon as matter and which part only dresses it. Section~\ref{sec:largeN} checks the two numbers this chain produces, the logarithm $\ell$ and the heating ratio $\ell+1$, against the full large-$N$ equations. With the plateau temperatures in hand, Section~\ref{sec:particle} derives the displacement memory of the boundary clocks and Section~\ref{sec:kb} tests it in real time. Section~\ref{sec:renyi} shows that the matter correlations keep a second, information-theoretic record, and Section~\ref{sec:gap} follows the junction to strong coupling, where the memory picture ends. Section~\ref{sec:limits} states the status of each claim and Section~\ref{sec:outlook} lists open directions, among them a quantum version of the memory. The appendices collect the bulk stress-tensor method (App.~\ref{app:bulk}), the real-time and replica solvers (App.~\ref{app:kb}), the timing of the clock response (App.~\ref{app:timing}), the Euclidean solutions behind the strong-coupling results (App.~\ref{app:euclid}), and the proof of the heat split for general $\Delta$ (App.~\ref{app:delta}).

\section{The boundary system}
\label{sec:setup}

We begin on the boundary, where everything is defined precisely, and collect the facts that any bulk description must reproduce. We follow~\cite{Vahedi2026SYK}. Each side $a=L,R$ has $N$ Majoranas with $\{\chi^a_i,\chi^b_j\}=\delta_{ij}\delta^{ab}$ and a $q=4$ SYK Hamiltonian with $\overline{(J^a_{ijkl})^2}=3!J^2/N^3$, drawn independently for the two sides:
\begin{equation}
H(t)=H_L+H_R+g(t)\,\OO,\qquad \OO=i\sum_{i=1}^N\chi^L_i\chi^R_i .
\end{equation}
At temperature $T=1/\beta$ the conformal propagator is
\begin{equation}
G_\beta(\tau)=b\left[\frac{\pi}{\beta J\,\sin(\pi\tau/\beta)}\right]^{1/2}\sgn\tau,\qquad b=(4\pi)^{-1/4},
\end{equation}
and each side has Schwarzian thermodynamics,
\begin{equation}
E_0(T)=E_{\rm gs}+\frac{2\pi^2\alpha_S N}{J}T^2,\qquad
S_0(T)=Ns_0+\frac{4\pi^2\alpha_S N}{J}T,\qquad
C_v=\frac{4\pi^2\alpha_S N}{J}T,
\label{eq:thermo0}
\end{equation}
with $\alpha_S\simeq0.0071$~\cite{MaldacenaStanford}. The retarded susceptibility of the link is~\cite{Vahedi2026SYK}
\begin{equation}
\chi^R_{\OO\OO}(t)=-\theta(t)\,\frac{\sqrt\pi N}{\beta J}\,\frac{1}{\sinh(\pi t/\beta)}\qquad(t\gg1/J),
\label{eq:chiR}
\end{equation}
the finite-temperature form of the $\Delta_\OO=\tfrac12$ result $\chi^R(\omega)/N=-(\sqrt\pi J)^{-1}[\ln(J/|\omega|)+i\tfrac\pi2\sgn\omega]$. We work in the window
\begin{equation}
g^2/J\ll T\ll J,\qquad g\ll T,\qquad N\gg1,
\end{equation}
which is above the gap of the coupled problem and makes the gravitational sector classical. Small temperature shifts need more: because the Schwarzian heat capacity is only $O(T/J)$ per Majorana, the sudden heating $\delta T_{\rm sud}$ of Sec.~\ref{sec:split} stays below $T$ only for (with $\ell$ the logarithm defined below)
\begin{equation}
g^2\;\lesssim\;\frac{16\pi^{5/2}\alpha_S}{\ell+1}\,T^2\;\approx\;\frac{2T^2}{\ell+1}.
\label{eq:window2}
\end{equation}
At $\beta J=50$ this is $g\lesssim0.013J$, much tighter than $g^2\ll TJ$. Beyond this edge the heating is strongly nonlinear: the exact large-$N$ thermodynamics gives a sudden heating of $35\%$ at $g=0.01J$ and about $100\%$ at $g=0.02J$, where the temperature doubles (Sec.~\ref{sec:largeN}).

\paragraph{Notation.} Two quantities recur throughout. The logarithm $\ell(T)\equiv-\sqrt\pi J\chi_s/N=\ln(\beta J)+c_0$ is the static susceptibility of the link in units of its conformal coefficient (Sec.~\ref{sec:split}); the large-$N$ equations give $c_0=-0.32$ (Sec.~\ref{sec:largeN}). The energy unit is $u\equiv g^2N/(4\sqrt\pi J)$. For the bulk probe field of Secs.~\ref{sec:cloud}--\ref{sec:heat} the analogous unit is $u_D$, defined there. $\Theta_a$ is the Rindler time of universe $a$ accumulated by the end of a protocol, and $\zeta$ labels Fourier exponents in Sec.~\ref{sec:renyi}.

\section{The bulk dual}
\label{sec:bulk}

We now ask what spacetime this boundary system describes. Each SYK system has its own nearly-AdS$_2$ dual. The task is to find how the link joins the two.

\subsection{Two Jackiw--Teitelboim spacetimes}

The low-energy dual of each SYK system is JT gravity coupled to matter~\cite{AlmheiriPolchinski,MSY,Jensen,EMV,KitaevSuh}:
\begin{equation}
\begin{split}
I_a={}&\frac{\phi_0}{16\pi G}\Big[\int\!\sqrt{-g}\,R+2\!\int_\partial\!\sqrt{-h}\,K\Big]
+\frac{1}{16\pi G}\int\!\sqrt{-g}\,\phi_a(R+2)\\
&+\frac{1}{8\pi G}\int_\partial\!\sqrt{-h}\,\phi_a(K-1)
+I_{\rm m}[\psi_a,g_a],
\end{split}
\end{equation}
in Lorentzian signature with mostly-plus metric (the Euclidean action is $-iI_a$ continued, with the familiar overall minus signs). The matter consists of $N$ bulk Majorana fields $\psi^i_a$ of mass $|m|=\tfrac14$ in units of the AdS radius, quantized so that the dual operator has $\Delta=\tfrac12-|m|=\tfrac14=\Delta_\chi$. The boundary value of the dilaton, $\phi_a|_\partial=\phi_r/\epsilon_c$ with $\epsilon_c$ the radial cutoff, sets the Schwarzian coupling, and the match $\CS\equiv\phi_r/8\pi G=\alpha_SN/J$ reproduces Eq.~\eqref{eq:thermo0}. As usual, this is a model of the SYK low-energy sector: the conformal two-point function, the Schwarzian and the energy fluxes are captured, while the tower of SYK operators beyond $\chi$ is not. All statements below use only these ingredients.

For $g=0$ the state is a product of two thermal states. Each side is then an AdS$_2$ black hole, and the two are disconnected. Because the disorder is independent, there is no averaged correlation between the two theories that could produce a shared geometry. This differs from~\cite{MaldacenaQi}, where the two systems are identical and the bulk is a single connected spacetime.

\subsection{The link as a time-dependent boundary condition}

Near the boundary of each spacetime (Poincaré-like radial coordinate $z\to0$), the bulk Majoranas behave as
\begin{equation}
\psi^i_a(z,t)\;\simeq\;z^{1-\Delta}\,\mathcal J^i_a(t)\,e_+\;+\;z^{\Delta}\,\mathcal V^i_a(t)\,e_-,
\label{eq:asym}
\end{equation}
with $e_\pm$ the two radial chirality eigenspinors. In the $\Delta=\tfrac14$ quantization, $\mathcal V^i_a$ is dual to $\chi^i_a$ (up to a fixed normalization $c_\Delta$) and $\mathcal J^i_a$ is its source. A multi-trace deformation $\int\dd t\,W[\mathcal V]$ of the boundary theory imposes $\mathcal J=\partial W/\partial\mathcal V$~\cite{Witten,BerkoozSeverShomer}. For the link $W=g(t)\,i\sum_i\mathcal V^i_L\mathcal V^i_R$ this gives the \emph{mixed, cross-universe} boundary condition
\begin{equation}
\mathcal J^i_L(t)=i\,c_\Delta\,g(t)\,\mathcal V^i_R(t),\qquad
\mathcal J^i_R(t)=-i\,c_\Delta\,g(t)\,\mathcal V^i_L(t).
\label{eq:bc}
\end{equation}
The source on one side is the response on the other. When $g(t)=0$ the two spacetimes are decoupled with standard boundary conditions. Where $g(t)\neq0$ the boundaries are partially transparent to each other: a fermion reaching the boundary of $L$ is re-emitted into $R$ with amplitude $\propto g(t)$. This is the bulk content of the ``shutter.'' What opens in time is a door at infinity between two universes, not an aperture inside one spacetime. The construction is the time-dependent, nearly-AdS$_2$ version of the double-trace coupling of two AdS spaces~\cite{AharonyClarkKarch,Kiritsis}. It contrasts with the Gao--Jafferis--Wall coupling~\cite{GaoJafferisWall}, which links the two boundaries of a single connected black hole and makes its wormhole traversable. Since $1/G\propto\CS\propto N$ and there are $N$ flavours, $G\,T_{\mu\nu}=O(N^0)$: the bulk fermions do backreact classically, but only on the dilaton. The metric stays locally AdS$_2$ because the dilaton equation of motion enforces $R=-2$ whenever $I_{\rm m}$ does not depend on $\phi$. All dynamics of the gravitational sector is therefore in the dilaton and the boundary particle.

\section{The cross-universe propagator}
\label{sec:cross}

The first test of the door is the correlator that crosses it: a fermion created in one universe and detected in the other.

To first order in $g$, solve the bulk Dirac equation in $R$ with the source supplied by Eq.~\eqref{eq:bc}. Let $K^{\rm ret}_a(x;s)$ be the retarded bulk-to-boundary propagator of universe $a$ in its thermal state, normalized so that $K^{\rm ret}_a(x;s)\to z^\Delta\,G^R_a(t-s)$ as $x=(z,t)$ approaches the boundary, and $K^{\rm adv}_a(y;s)$ the advanced one, supported at $t_y<s$. Then for a bulk point $x$ in $L$ and a bulk point $y$ in $R$,
\begin{equation}
\langle\psi_L(x)\,\bar\psi_R(y)\rangle^{\rm ret}_{(1)}=i\int\dd s\;g(s)\,K^{\rm ret}_L(x;s)\,\bar K^{\rm adv}_R(y;s)
\label{eq:cross}
\end{equation}
up to the spinor structure, which follows from $e_\pm$ in Eq.~\eqref{eq:asym}. On the boundary, Eq.~\eqref{eq:cross} reduces to Proposition~1 of~\cite{Vahedi2026SYK}, $\delta G^R_{LR}(t_x,t_y)=i\int\dd s\,G^R_L(t_x-s)\,g(s)\,G^R_R(s-t_y)$, including the factor of $i$ checked there against exact diagonalization. It is undressed in the bulk for the same reason it is undressed on the boundary: the two universes share no interaction vertex, so the only path from $x$ to $y$ runs through the boundary.

Equation~\eqref{eq:cross} makes the causal structure explicit. In Poincaré coordinates the scalar part of the bulk-to-boundary kernel is $K_\Delta\propto[z/(z^2-(t-s-i\varepsilon)^2)]^\Delta$, whose retarded part is supported on and inside the future light cone of the boundary point $s$ and whose advanced part on and inside its past light cone. Eq.~\eqref{eq:cross} is nonzero only for $t_y<s<t_x$: a signal emitted at $y$ in $R$ reaches $x$ in $L$ only if (i) it reaches the boundary of $R$ at some time $s$, which in AdS$_2$ takes a finite boundary time, (ii) $g(s)\neq0$, and (iii) $x$ lies in the causal future of the boundary point $s$ of $L$. The same holds with $L$ and $R$ exchanged. There is no shortcut through a throat. A signal sent while the door is closed is not stored at the boundary; it reflects back into $L$. The memory discussed below is therefore not a memory of signals but of energy.

At finite temperature the thermal kernels follow from the Poincaré ones by the map to Rindler time, $t\mapsto\tanh(\pi t/\beta)$, which is also the reparametrization through which the boundary particle enters (Sec.~\ref{sec:particle}).

\section{Energy through the junction}
\label{sec:flux}

Opening the door does work on both universes. Before asking where that energy ends up, we track how much of it enters through the boundary, and when.

\subsection{An exact flux identity}

Because only the link depends on time, $\dd\langle H_L\rangle/\dd t=i\,g\,\langle[\OO,H_L]\rangle$, and the same holds for $R$. After disorder averaging the problem is symmetric under the exchange $\chi^L_i\to\chi^R_i$, $\chi^R_i\to-\chi^L_i$, which swaps $H_L$ and $H_R$ and leaves $\OO$ invariant (a plain swap would reverse the sign of $\OO$), so $\dd\langle\OO\rangle/\dd t=2i\langle[H_L,\OO]\rangle$, and therefore
\begin{equation}
\frac{\dd\langle H_L\rangle}{\dd t}=\frac{\dd\langle H_R\rangle}{\dd t}=-\frac{g(t)}{2}\,\frac{\dd\langle\OO\rangle}{\dd t}
\label{eq:fluxid}
\end{equation}
which holds for disorder-averaged expectation values, at any $N$, for any protocol and any initial state invariant under this exchange. In the bulk, $\langle H_a\rangle$ is the energy of universe $a$ measured at its boundary, and Eq.~\eqref{eq:fluxid} is the energy flux the cross-universe boundary condition~\eqref{eq:bc} injects into each spacetime. It is the symmetric, two-sided case of the system--bath flux of~\cite{AMS}. The exchange symmetry turns the flux into a total derivative of $\langle\OO\rangle$ weighted by $g$. So the energy each universe receives depends on the protocol only through $g(t)$ and the response $\langle\OO\rangle(t)$.

\subsection{Sudden opening}

To second order, $\langle\OO\rangle(t)=\int\dd s\,\chi^R_{\OO\OO}(t-s)\,g(s)$. For a step $g(t)=g\,\theta(t)$ from the decoupled thermal state, Eqs.~\eqref{eq:fluxid} and~\eqref{eq:chiR} give
\begin{equation}
\delta\langle H_L\rangle(t)=\frac{g^2N}{2\sqrt\pi J}\,
\ln\frac{\coth(\pi t_c/2\beta)}{\coth(\pi t/2\beta)}\qquad(t>t_c),
\label{eq:Esud}
\end{equation}
with $t_c\sim1/J$ the ultraviolet scale at which Eq.~\eqref{eq:chiR} is cut off. Two features have a direct bulk reading.
\begin{itemize}[leftmargin=*]
\item \emph{Relaxation at a quasinormal rate.} At late times $\delta\langle H_L\rangle$ approaches its final value as $e^{-\pi t/\beta}=e^{-2\pi T(\Delta_\chi+\Delta_\chi)t}$. The rate is the sum of the lowest quasinormal rates of the two $\Delta=\tfrac14$ fields, one in each universe, so the decay is the product of the two decays, as Eq.~\eqref{eq:cross} requires.
\item \emph{A logarithmic total.} The final value is $\frac{g^2N}{2\sqrt\pi J}\,\ell$, with $\ell=\ln(\beta J)+c_0$. It is dominated by $\ln\beta J$, from all scales between $T$ and $J$. This is the $\Delta_\OO=\tfrac12$ logarithm of~\cite{Vahedi2026SYK} in the language of energy.
\end{itemize}

\subsection{Finite ramps}

\begin{figure}[t]
\centering
\includegraphics[width=\linewidth]{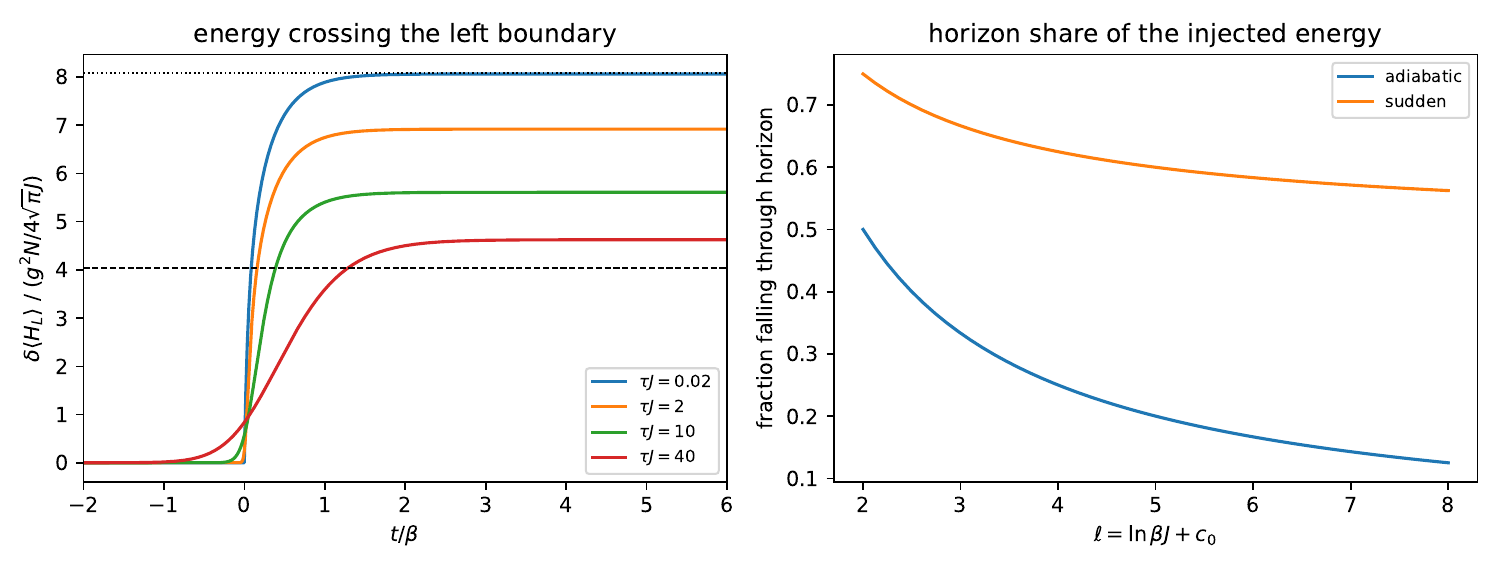}
\caption{Left: energy crossing the boundary of universe $L$, Eq.~\eqref{eq:fluxid}, for $\tanh$ openings with $\beta J=50$, in units of $g^2N/(4\sqrt\pi J)$. Dotted: sudden prediction $2\ell$. Dashed: adiabatic prediction $\ell$. Right: fraction of the injected energy that reaches the horizon, Eq.~\eqref{eq:share}.}
\label{fig:flux}
\end{figure}

For the opening $g(t)=\tfrac g2\,[1+\tanh(t/\tau)]$, which rises from $0$ to $g$ over a time of order $\tau$ (the $\tanh$ protocol of~\cite{Vahedi2026SYK} without its closing), we evaluated Eq.~\eqref{eq:fluxid} numerically with the regulated kernel $\chi^R(t)\to\chi^R(t)(1-e^{-Jt})$ at $\beta J=50$ (Fig.~\ref{fig:flux}). With this regulator, $\ell=4.04$. The constant $c_0$ in $\ell$ depends on the scheme; every other value of $\ell$ quoted below is from the full large-$N$ equations. The sudden limit reaches $8.06$ in units of $u\equiv g^2N/(4\sqrt\pi J)$, against the prediction $2\ell=8.08$. As $\tau$ grows the total decreases toward the adiabatic value $\ell\,u$ derived in Sec.~\ref{sec:split}, reaching $4.63\,u$ at $\tau J=40$ ($\tau\approx0.8\beta$). The regulator fixes $c_0$; in the full large-$N$ model $\ell(\beta J=50)=3.60$ (Sec.~\ref{sec:largeN}), so the totals there are $7.21u$ (sudden) and $3.60u$ (adiabatic). The ratio of $2$ does not depend on the regulator.

\section{Where the energy settles: horizon and cloud}\label{sec:cloud}
\label{sec:split}

After the link has been open for a time longer than $\beta$, each universe settles into a new equilibrium. Here we ask how its energy is then divided between the black hole and whatever lives outside it.

To second order the free energy of the coupled system is
\begin{equation}
F(T,g)=2F_0(T)+\tfrac12\chi_s(T)\,g^2,\qquad
\chi_s=-\int_0^\beta\dd\tau\,\langle\OO(\tau)\OO\rangle_0=-\frac{N}{\sqrt\pi J}\,\ell(T),
\label{eq:F}
\end{equation}
where the coefficient of the logarithm follows from $\int_0^\beta G_\beta^2=(2b^2/J)\ln(\beta/\tau_c)+\dots$ with $2b^2=1/\sqrt\pi$. Hence
\begin{equation}
\begin{gathered}
S_2=-\frac{g^2}{2}\partial_T\chi_s=-\frac{g^2N}{2\sqrt\pi JT},\qquad
E_2=F_2+TS_2=-2u\,(\ell+1),\\
\langle\OO\rangle=\chi_sg,\qquad u\equiv\frac{g^2N}{4\sqrt\pi J}.
\end{gathered}
\label{eq:S2E2}
\end{equation}
In the coupled equilibrium state at temperature $T$, using $\langle H_L+H_R\rangle=E-g\langle\OO\rangle$,
\begin{equation}
\langle H_L\rangle=E_0(T)+(\ell-1)\,u .
\label{eq:HLeq}
\end{equation}

\paragraph{Bulk reading.} The temperature of universe $L$ is the temperature of its horizon, and $E_0(T)-E_{\rm gs}$ is the mass $M_L$ of its black hole. By Eq.~\eqref{eq:HLeq}, the boundary energy exceeds the horizon mass by $(\ell-1)u$. This energy belongs to a static matter configuration outside the horizon, held in place by the boundary condition~\eqref{eq:bc}: a \emph{cloud} of correlated $L$--$R$ fermion pairs, dual to $\langle\OO\rangle\neq0$. As shown below, the cloud is counted together with the boundary term of that condition; the bulk matter stress tensor alone is negative. The energy injected by the junction is therefore shared between the horizons and the clouds.

\paragraph{Adiabatic opening.} For a ramp slow compared with $\beta$ the total entropy is conserved, $2C_v\,\delta T/T+S_2=0$, so
\begin{equation}
\delta T_{\rm ad}=\frac{g^2}{16\pi^{5/2}\alpha_S\,T}\;\simeq\;\frac{g^2}{2T},
\qquad \delta M_L=u,\qquad \delta\langle H_L\rangle=\ell\,u .
\label{eq:Tad}
\end{equation}
On the boundary, the Schwarzian entropy of each side rises by $\delta S_0=C_v\,\delta T_{\rm ad}/T=-S_2/2=u/T$, which offsets the entropy deficit $S_2/2$ of the coupled state. In the bulk this rise is not all horizon area. The cloud dresses the horizon: at fixed temperature it lowers $\phi_h/4G$ by $0.282\,u/T$, and only the remaining heat crosses the horizon as matter (Sec.~\ref{sec:heat}). The horizon area of each side therefore grows by $\Gamma(\tfrac34)^4u/\pi T\simeq0.718\,u/T$, not by $u/T$, and this growth cancels the entropy deficit of the bulk matter, which becomes correlated across the junction (Eq.~\eqref{eq:Sgen}). This is what a reversible process requires: the generalized entropy $\sum_a A_a/4G+S_{\rm matter}$ is unchanged by a slow opening. What grows by $u/T$ is $S_0(T)$, the entropy that the decoupled formula assigns to the shifted Hawking temperature; it differs from the area because the cloud's radial pressure changes the relation between $T$ and $\phi_h$. The Schwarzian value of $\delta T_{\rm ad}$ in Eq.~\eqref{eq:Tad} holds for $\beta J\to\infty$. At $\beta J=30$--$80$ the large-$N$ heat capacity corresponds to an effective $\alpha_S^{\rm eff}\simeq0.0094$, so $\delta T_{\rm ad}=-TS_2/2C_v$ is about $25\%$ smaller than the asymptotic formula (Sec.~\ref{sec:largeN}). All ratios below use only $S_2$ and $E_2$ and are not affected.

\paragraph{Sudden opening.} The energy is unchanged at the jump. After thermalization, which takes a time of order $\beta$ in SYK~\cite{Eberlein} (in the bulk, a time of order the inverse quasinormal rate),
\begin{equation}
\delta T_{\rm sud}=(\ell+1)\,\delta T_{\rm ad},\qquad \delta M_L=(\ell+1)\,u,\qquad \delta\langle H_L\rangle=2\ell\,u,
\label{eq:Tsud}
\end{equation}
in agreement with the total of Eq.~\eqref{eq:Esud} and with Fig.~\ref{fig:flux}. The share of the injected energy that falls into the horizon is
\begin{equation}
\frac{\delta M_L}{\delta\langle H_L\rangle}=\begin{cases}1/\ell & \text{adiabatic},\\ (\ell+1)/2\ell & \text{sudden}.\end{cases}
\label{eq:share}
\end{equation}
A slow opening mostly builds the cloud. A sudden one sends more than half of the energy through the horizon, because the high-frequency part of the injection excites the matter far above $T$ and the matter then falls in. The extra Schwarzian entropy, $\ell\,u/T$ per side, is the entropy produced by the quench.

\begin{figure}[t]
\centering
\includegraphics[width=0.72\linewidth]{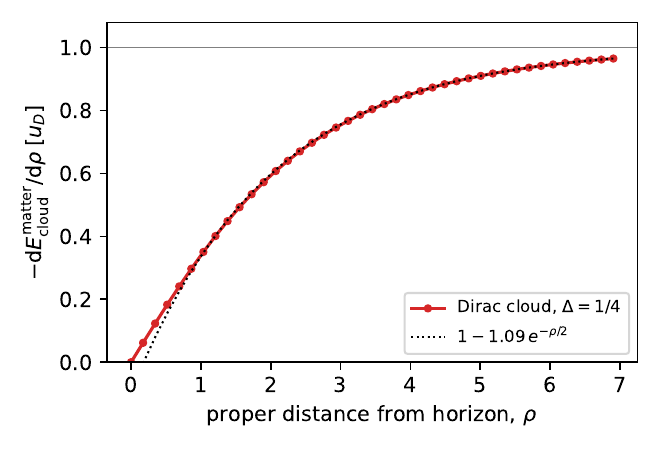}
\caption{Minus the Killing energy of the bulk matter cloud per unit proper distance $\rho$ from the horizon, in units of $u_D=g^2C^2$: a canonically normalized Dirac fermion with $\Delta=\tfrac14$ in the thermal AdS$_2$ disk, at $O(g^2)$ in the double-trace link. The matter density tends to $-u_D$ toward the boundary, so its energy falls as $-u_D\ln(1/z_c)$. The positive boundary value $(\ell-1)u$ requires the boundary term of the alternate quantization.}
\label{fig:cloud}
\end{figure}

\paragraph{The cloud as a bulk stress tensor.} The boundary energy says that a cloud exists; the bulk should say where it sits. In each Euclidean thermal disk we take a free Dirac fermion of mass $m=\tfrac14$ in alternate quantization, so that its boundary dual has $\Delta=\tfrac14$, normalized canonically; one Dirac field represents a pair of the Majorana flavours. We write its energy unit as $u_D=g^2C^2$, the coefficient of its susceptibility logarithm; it plays the role of $u$ for the probe, so that ratios such as $X/u_D$ can be compared directly with the SYK values in units of $u$. Its boundary two-point coefficient is then $C=\Gamma(\tfrac34)/\sqrt\pi\,\Gamma(\tfrac14)$. At $O(g^2)$ the double-trace link changes the bulk propagator of universe $L$ by
\begin{equation}
\delta S(w,w')=g^2\!\int_0^\beta\!\!\dd\tau_1\dd\tau_2\,K(w;\tau_1)\,G^R_\beta(\tau_{12})\,\bar K(\tau_2;w'),
\label{eq:dS}
\end{equation}
with $K$ the spinor bulk-to-boundary propagator, $K\propto z^{1/4}(z\gamma^z+x\gamma^x)(z^2+x^2)^{-3/4}P_+$ in Poincar\'e coordinates, mapped to the thermal disk. We point-split the Dirac stress tensor and integrate the Killing energy density from the bifurcation point to a radial cutoff $z_c$ (App.~\ref{app:bulk}). With the sign fixed by $T_{tt}=-T^{E}_{\tau\tau}$, which the real-time calculation below confirms, the result (Fig.~\ref{fig:cloud}) is
\begin{equation}
E^{\rm matter}_{\rm cloud}=-u_D\big[\ln(1/z_c)+c_b\big],\qquad \frac{\dd E^{\rm matter}_{\rm cloud}}{\dd\rho}=-u_D\big(1-1.09\,e^{-\rho/2}+\dots\big),
\label{eq:cloudbulk}
\end{equation}
where $\rho$ is the proper distance from the horizon; the second form is an expansion valid for $\rho\gtrsim1$, while near the horizon the density vanishes linearly in $\rho$ (Eq.~\eqref{eq:Xeh}). The coefficient of the logarithm is $-1.0000$ to $10^{-5}$, and $c_b=-2.02$ for this cutoff. The matter stress tensor alone therefore does \emph{not} give $\langle H_L\rangle-E_0=(\ell-1)u$: its logarithm has the right size and the opposite sign.

\paragraph{The boundary term.} The missing energy is in the boundary condition itself. For a field in alternate quantization with a double-trace condition, the boundary Hamiltonian is the bulk Killing charge plus a boundary term built from the leading falloff, and that term must supply the difference. Its value follows from the symplectic flux. For each Majorana the radial current at the boundary is $\propto(\mathcal J^i_a\partial_t\mathcal V^i_a-\mathcal V^i_a\partial_t\mathcal J^i_a)$. With the condition~\eqref{eq:bc} the two universes' fluxes no longer vanish separately, but their sum is the explicit time derivative of the multi-trace functional, $\dot g\,\partial_g W$. The sum of the two Killing charges therefore obeys $\tfrac{\dd}{\dd t}(E^K_L+E^K_R)=\dot g\langle\OO\rangle=\tfrac{\dd}{\dd t}\langle H\rangle$, so $E^K_L+E^K_R=\langle H_L+H_R+g\OO\rangle$ up to a constant fixed at $g=0$. We define the boundary term of universe $a$ once, as the difference between its boundary energy and its bulk Killing charge,
\begin{equation}
B_a\equiv\langle H_a\rangle-E^K_a=-\gamma_B\,g\langle\OO\rangle .
\label{eq:Bterm}
\end{equation}
By $L\leftrightarrow R$ symmetry each universe carries half of the double-trace term, so $\gamma_B=\tfrac12$, and a real-time check confirms this value (App.~\ref{app:bulk}). In equilibrium $B_a=-\tfrac12\chi_sg^2=2\ell u$: the bulk Killing energy of the two universes equals the full boundary Hamiltonian, double-trace term included. For the probe in a fixed background, $E^{\rm matter}_{\rm cloud}+B_L=\langle H_L\rangle_{\rm probe}-E_0=\ell u+X$, with $X$ from Eq.~\eqref{eq:Xbath}; the static logarithms therefore match for $\ell=\ln(1/z_c)+c_b+X/u$.

The profile shows where the matter correlation sits. Its density vanishes at the horizon and tends to $-u$ per unit proper length toward the boundary, spread evenly over the throat. The positive $(\ell-1)u$ of Eq.~\eqref{eq:HLeq} is therefore a property of the boundary energy, boundary term included, and not of a positive energy reservoir in the bulk matter.

\section{Where the heat goes: infalling matter and horizon dressing}\label{sec:heat}

Equilibrium fixes how the energy is shared at the end, but not how it gets there. We now follow the opening in real time, in the bulk, and ask which part of the heat actually crosses the horizon.

\begin{figure}[t]
\centering
\includegraphics[width=0.5\linewidth,trim=0 0 309.6 0,clip]{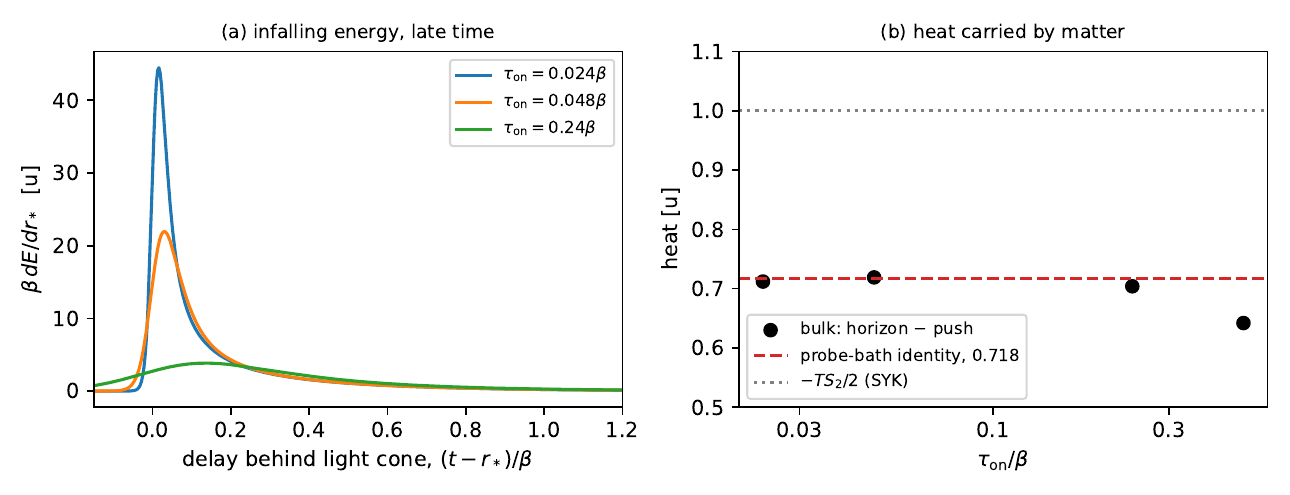}\includegraphics[width=0.5\linewidth]{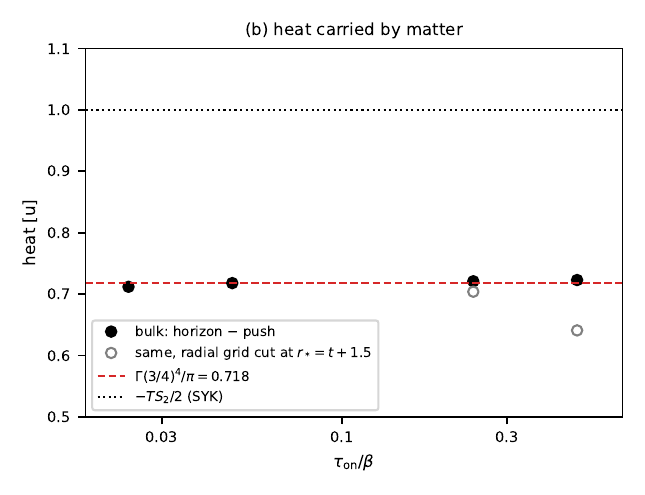}
\caption{Real-time bulk stress tensor after an opening, for the probe Dirac field of Fig.~\ref{fig:cloud}. (a) Killing energy that has left the static cloud, per unit tortoise coordinate, against the delay behind the light cone, at late times, for three switch-on widths. (b) Horizon energy minus the boundary push, for four widths (filled circles). Open circles: the two widest ramps on a radial grid cut at $r_*=t+1.5$, which misses the early part of the front. Dashed: the closed form $\Gamma(\tfrac34)^4/\pi$; dotted: the SYK heat $-TS_2/2=u$.}
\label{fig:rt}
\end{figure}

\paragraph{The opening in real time.} We follow the same probe field through an opening. At $O(g^2)$ the Keldysh correction to the equal-time bulk propagator is the Langreth sum $K^R\Sigma^R\bar K^>+K^R\Sigma^>\bar K^A+K^>\Sigma^A\bar K^A$, with $\Sigma=g^2G_\beta$ and every function continued from the Euclidean disk. The point splitting is removed by extrapolation (App.~\ref{app:bulk}). The coupling is switched on as a $\tanh$ of width $\tau_{\rm on}$. At late times the profile at fixed radius returns to the static one, Eq.~\eqref{eq:cloudbulk}, to $0.6\%$. The rest of the energy falls in (Fig.~\ref{fig:rt}a). The opening emits a front on the light cone, at tortoise distance $r_*$ equal to the elapsed time, which carries $u[\ln(\beta/\tau_{\rm on})+0.31]$. A tail follows that decays roughly as $e^{-\pi(t-r_*)/\beta}$. At $\tau_{\rm on}=0.048\beta$, half of the infalling energy lies within $0.08\beta$ of the front and its mean delay is $0.17\beta$.

\paragraph{The infalling heat is not the whole heat.} Subtracting the push, computed independently on the boundary for the same ramp, leaves the heat carried by the matter: $0.712u$, $0.718u$, $0.721u$ and $0.723u$ for $\tau_{\rm on}/\beta=0.024$, $0.048$, $0.24$ and $0.48$ (Fig.~\ref{fig:rt}b). For the two widest ramps the radial grid must extend beyond $r_*=t+1.5$ (in units $\beta=2\pi$) to contain the part of the front emitted well before the ramp centre; a grid cut there gives $0.704u$ and $0.641u$ (open circles in Fig.~\ref{fig:rt}b). Thermodynamics asks for $u$; the closed form below gives $0.718u$. The shortfall is a property of any probe field. To see this, treat universe $L$ as a free bath whose spectral function is the thermal conformal one at $T$. Its coupled equilibrium then has
\begin{equation}
\langle H_L\rangle-E_0=\ell u+X,\qquad X=-\frac{g^2}{2\pi}\int\dd\nu\,n_F'(\nu)\,\mathrm{Im}\big[\nu\,G^R_\beta(\nu)^2\big]=-0.7178\,u_D,
\label{eq:Xbath}
\end{equation}
with $G^R_\beta(\nu)=-i\sqrt{2\pi}\,C\,\Gamma(\tfrac14-i\nu\beta/2\pi)/\Gamma(\tfrac34-i\nu\beta/2\pi)$ in units $\beta=2\pi$. The integral is cut off by $n_F'$ and needs no regulator. It is a boundary computation, so the bulk front and tail account for all the heat that a fixed background can carry.

\paragraph{The rest of the heat is in the dilaton.} The remaining $0.282u$ of $-TS_2/2$ comes from the temperature dependence of the conformal spectral function. $S_2$ differentiates $G_\beta$ at fixed operator, while the bath holds the spectrum fixed. In JT gravity the spectrum changes with $T$ only through the background, so this part must sit in the dilaton, and we compute it there. For a static source in the black hole $\dd s^2=-f\dd t^2+\dd r^2/f$, $f=r^2-r_h^2$, the $rr$ dilaton equation reads $\phi-r\phi'=-8\pi G\,p$, with $p=T^r{}_r$ the radial pressure. Conservation, $(\sqrt f\,p)'=-r\varepsilon/\sqrt f$, with regularity at the horizon fixes $p$ from the energy density $\varepsilon$. The cloud's pressure, positive since its energy density is negative, falls off as $\rho\,e^{-\rho}$, fast enough that the boundary normalization $\phi\to\phi_r r$, and hence the temperature $T=r_h/2\pi$, are unchanged. The horizon value $\phi_h$ moves, and with $S_{\rm hor}=\phi_h/4G$ this gives
\begin{equation}
T\,\delta S_{\rm hor}\big|_T=\int_0^\infty\!\dd\rho\,(\coth\rho-1)\,\frac{\dd E^{\rm matter}_{\rm cloud}}{\dd\rho}=-0.28223\,u,
\label{eq:dressing}
\end{equation}
using the static profile of Eq.~\eqref{eq:cloudbulk}. The prediction $-1-X/u=-0.28223$ holds to $10^{-6}$. The weight $\coth\rho-1$ is concentrated within about one AdS radius of the horizon, so the dressing is set by the inner part of the cloud. The same weight follows in one step from the $tt$ equation, which for a static source takes the total-derivative form $\tfrac{\dd}{\dd r}(r\phi-f\phi')=8\pi G\,\varepsilon$. Integrate it at fixed $r_h$ from the horizon, where $f=0$ and the left side is $r_h\phi_h$, to a cutoff $r_c$. At the cutoff the $rr$ equation turns the left side into $r_h^2\phi/r-8\pi G\,fp/r$; its first term is unchanged at fixed temperature, and $fp/r\to\sqrt f\,p=-\int_0^{\rho_c}\dd\rho\,\coth\rho\,\dd E^{\rm matter}_{\rm cloud}/\dd\rho$ by conservation. Hence $T\delta S_{\rm hor}|_T=r_h\delta\phi_h/8\pi G=-E^{\rm matter}_{\rm cloud}+\int\coth\rho\,\dd E^{\rm matter}_{\rm cloud}$, which is Eq.~\eqref{eq:dressing}. The logarithm of the cloud is carried at the cutoff by the radial pressure, not by the mass of the black hole. The first law then closes: $\langle H_L\rangle-E_0=T\delta S_{\rm hor}+(\ell u+X)=(\ell-1)u$. At fixed temperature, the cloud shrinks the horizon by $0.282u/T$. Read through the boundary temperature, the black hole therefore gains $u$ of heat, of which $0.718u$ arrives as infalling matter and $0.282u$ is this dressing. The dressing does not cross the horizon.

\paragraph{Entropy bookkeeping.} The same split holds for entropy. In the fixed-spectrum bath, the free energy per side is $F_2=-\ell u$, the same as for SYK, while the energy including half of the double-trace term is $(\ell u+X)-2\ell u$. Hence the bulk matter carries $T\delta S_{\rm matter}|_T=X=-0.718u$ per side. At fixed temperature the SYK deficit $TS_2/2=-u$ is therefore shared between the matter, $-0.718u$, and the horizon dressing, $-0.282u$. In an adiabatic opening, $T$ rises by $\delta T_{\rm ad}=u/C_v$; the area grows through $S_0$ by $u/T$ and shrinks through the dressing by $0.282u/T$, a net $+0.718u/T$, which is the heat that the Raychaudhuri equation below lets through the horizon. Per side,
\begin{equation}
\delta\Big(\frac{A}{4G}\Big)=+\frac{\Gamma(\tfrac34)^4}{\pi}\,\frac uT,\qquad
\delta S_{\rm matter}=-\frac{\Gamma(\tfrac34)^4}{\pi}\,\frac uT,\qquad
\delta S_{\rm gen}=0 .
\label{eq:Sgen}
\end{equation}
The quantity that grows by $u/T$ is the Schwarzian entropy $S_0(T)$ at the shifted temperature, not the area. Its sign and weight follow from the JT field equations alone, without input from the prediction (App.~\ref{app:bulk}).

\paragraph{A closed form for the split.} The numbers $0.718$ and $0.282$ have a closed form. Near the horizon $\dd E^{\rm matter}_{\rm cloud}/\dd\rho=\varepsilon_h\,\rho+O(\rho^3)$, and
\begin{equation}
X=2\,\varepsilon_h=-\frac{\Gamma(\tfrac34)^4}{\pi}\,u_D=-\frac{4\pi^3}{\Gamma(\tfrac14)^4}\,u_D=-0.7177700110\,u_D .
\label{eq:Xeh}
\end{equation}
The probe heat is twice the cloud's energy density on the horizon. Both sides follow in closed form. Since only ratios to $u_D$ enter the comparison with SYK, elsewhere in this section we write the probe values in units of $u$, with $u_D\to u$.

\emph{Horizon side.} In the Euclidean disk the bifurcation point is the centre, and the static cloud is invariant under rotations about it. There $T_{\mu\nu}$ is proportional to $g_{\mu\nu}$, so $\varepsilon_h=-\tfrac12T^\mu{}_\mu$, which for the Dirac field is $-\tfrac m2\,\delta\langle\bar\psi\psi\rangle$. A spinor at the centre couples only to the angular modes $e^{\pm i\tau/2}$, so in the convolution of Eq.~\eqref{eq:dS} only the lowest Matsubara frequency $\omega_0=\pi T$ survives. Truncating the boundary kernel to $\omega_0$ reproduces the full value to machine precision, and gives $\varepsilon_h=g^2G(i\pi T)^2/32=-2\pi^3u/\Gamma(\tfrac14)^4$ at $\beta=2\pi$.

\emph{Boundary side.} Write $q(\omega)=\omega\,\Gamma(\omega+\tfrac14)^2/\Gamma(\omega+\tfrac34)^2$, so that $\nu\,G^R(\nu)^2=-2\pi i\,C^2q(-i\nu)$ with $\nu$ in units of $2\pi T$. The Abel--Plana formula turns Eq.~\eqref{eq:Xbath} into
\begin{equation}
X=-u+u\sum_{n\ge0}q'(n+\tfrac12),
\end{equation}
where the first term, $-u$, is $-u$ times the continuum integral $\int_0^\infty q'=q(\infty)-q(0)=1$, and the sum runs over the fermionic Matsubara frequencies. The sum follows from Dougall's well-poised ${}_5F_4$ theorem. With $a=2w$, $b=c=w+\tfrac14$ and $d=1$, the term ratio of Dougall's series is exactly $q(n+w)/q(w)$. Continuing in $d$ and differentiating in $w$ gives
\begin{equation}
\sum_{n\ge0}q'(n+w)=1-\frac{\dd}{\dd w}\left[\frac{\Gamma(w+\tfrac14)}{\Gamma(w-\tfrac14)}\right]^2 .
\label{eq:dougall}
\end{equation}
\emph{Proof.} For general $d$ the series is $S(w,d)=\sum_{n\ge0}q(n+w)f_n(w,d)$ with $f_n=(2w)_n(d)_n/[(1+2w-d)_n\,n!]$, and Dougall's theorem gives it in closed form for $\mathrm{Re}\,d<\tfrac12$; at $d=1$ its closed form is $-[\Gamma(w+\tfrac14)/\Gamma(w-\tfrac14)]^2$. Write $S=\sum(q-1)f_n+\sum f_n$ and differentiate in $w$:
\begin{equation}
\partial_wS=\sum_{n}q'(n+w)\,f_n+\sum_n\big[q(n+w)-1\big]\,\partial_wf_n+\partial_w\sum_nf_n .
\end{equation}
Since $q(\omega)-1=O(\omega^{-2})$ (the $1/\omega$ term of $\Gamma(\omega+\tfrac14)^2/\Gamma(\omega+\tfrac34)^2$ vanishes), $q'=O(\omega^{-3})$ and $f_n=O(n^{2d-2})$ up to logarithms, the first two sums converge and are analytic for $\mathrm{Re}\,d<\tfrac32$. At $d=1$, $f_n=1$ and $\partial_wf_n=0$, so they reduce to $\sum q'(n+w)$ and $0$. The last sum is Gauss's ${}_2F_1(2w,d;1+2w-d;1)=\Gamma(1+2w-d)\Gamma(1-2d)/[\Gamma(1-d)\Gamma(1+2w-2d)]$, meromorphic in $d$ and equal to $-(2w-1)/2$ at $d=1$, with $w$-derivative $-1$. Both sides of the identity are analytic in $d$ and agree for $\mathrm{Re}\,d<\tfrac12$, so they agree at $d=1$, which gives Eq.~\eqref{eq:dougall}. The term $-1$ from the Gauss sum is the origin of the constant $1$. We also checked Eq.~\eqref{eq:dougall} numerically to $10^{-30}$ at $w=0.3,\,0.5,\,0.9,\,1.7$. At $w=\tfrac12$ the derivative is $2\pi\,\Gamma(\tfrac34)^2/\Gamma(\tfrac14)^2$, using $\psi(\tfrac34)-\psi(\tfrac14)=\pi$. This gives Eq.~\eqref{eq:Xeh}, $X=g^2G(i\pi T)^2/16$.

Both sides are therefore set by the lowest Matsubara mode. At the horizon this is kinematic. In the bath it is the content of Dougall's sum, which collapses the Matsubara series onto its first term. The dressing and the matter share of the heat follow:
\begin{equation}
T\,\delta S_{\rm hor}\big|_T=-u\Big(1-\frac{\Gamma(\tfrac34)^4}{\pi}\Big)=-0.2822299890\,u,\qquad \frac{Q_{\rm matter}}{Q}=\frac{\Gamma(\tfrac34)^4}{\pi}.
\label{eq:dressclosed}
\end{equation}
The numerical value $-0.28223u$ of Eq.~\eqref{eq:dressing} agrees. The scope of this result should be stated. The total Clausius heat, $u$ per side, is a thermodynamic property of SYK. Its split into $\Gamma(\tfrac34)^4/\pi$ of infalling matter and the remainder in the dilaton is a theorem of the effective bulk model, JT gravity with free $\Delta=\tfrac14$ matter whose spectrum is fixed by the background. Microscopic SYK has an infinite tower of interacting bulk fields, and the boundary clock measures only the combined Schwarzian heat $Q_{\rm Sch}=\delta W_{\rm push}+u$, so the real-time SYK data of Sec.~\ref{sec:kb} cannot resolve the split. The factor $2$ is $1/\Delta_\OO$, where $\Delta_\OO=2\Delta$ is the dimension of the link operator. We repeated both sides for a canonically normalized Dirac field of general $\Delta$: the bath integral~\eqref{eq:Xbath} with $G^R_\beta(\nu)=-2i\cos(\pi\Delta)\Gamma(1-2\Delta)\,C_\Delta\,\Gamma(\Delta-i\nu)/\Gamma(1-\Delta-i\nu)$ and $C_\Delta=\Gamma(\Delta+\tfrac12)/\sqrt\pi\,\Gamma(\Delta)$, and the stress tensor at the centre of the disk. For $\Delta=0.10$, $0.15,\dots,0.45$ the two obey
\begin{equation}
X=\frac{\varepsilon_h}{2\Delta}=\frac{\varepsilon_h}{\Delta_\OO}
\label{eq:XehD}
\end{equation}
to $10^{-15}$. In fact Eq.~\eqref{eq:XehD} holds exactly for every $0<\Delta<\tfrac12$, and both sides have a closed form,
\begin{equation}
X=\frac{m^2\tan(\pi\Delta)}{4\Delta}\,g^2G(i\pi T)^2,\qquad \varepsilon_h=\frac{m^2\tan(\pi\Delta)}{2}\,g^2G(i\pi T)^2,\qquad m=\tfrac12-\Delta ,
\label{eq:XDclosed}
\end{equation}
which reduce to $g^2G^2/16$ and $g^2G^2/32$ at $\Delta=\tfrac14$. The proof is in App.~\ref{app:delta}. On the horizon side the spinor at the centre of the disk is again a pure lowest Matsubara mode for every $\Delta$. On the boundary side Dougall's theorem is not needed: the sum over Matsubara frequencies telescopes, because $Q(w)=[\Gamma(w+\Delta)/\Gamma(w-\Delta)]^2$ obeys $Q(w+1)-Q(w)=4\Delta\,q_\Delta(w)$ with $q_\Delta(\omega)=\omega\,\Gamma(\omega+\Delta)^2/\Gamma(\omega+1-\Delta)^2$. The factor $1/\Delta_\OO$ in Eq.~\eqref{eq:XehD} is this $4\Delta$: it is the jump of $Q$ across one Matsubara step. The horizon energy, by contrast, is linear in the bulk mass $m$ through the trace $-\tfrac m2\delta\langle\bar\psi\psi\rangle$. Within JT gravity with free matter of any dimension $0<\Delta<\tfrac12$, the matter fraction of the Clausius heat is therefore fixed in closed form by the scaling dimension of the link operator.

\paragraph{Real-time dressing.} Along the future horizon, where $g_{vv}=0$, the $vv$ equation is the JT Raychaudhuri equation $\partial_v^2\phi-2\pi T\,\partial_v\phi=-8\pi G\,T_{vv}$. With the teleological condition it gives
\begin{equation}
T\,\Delta S_{\rm EH}(v)=\int_{-\infty}^v\!\dd v'\,T_{vv}+\int_v^\infty\!\dd v'\,e^{-2\pi T(v'-v)}\,T_{vv}.
\end{equation}
This lets us watch the horizon grow. We read $T_{vv}(v)$ off the real-time profile at late Killing time, at fixed $v=t-r_*$ deep in the throat. Table~\ref{tab:rtbudget} collects the real-time budget for $\tau_{\rm on}=0.048\beta$. The flux tail decays at about $0.53\times2\pi T$, and the event-horizon entropy anticipates the opening.

The dressing, by contrast, is invisible in the flux. A static regular cloud has $T_{vv}\propto f^2\to0$ on the horizon, so the dressing never appears in the flux. It enters only through the relation between the horizon and the boundary energy. The Schwarzian energy must therefore exceed the infalling flux by $0.282u$ per side. At $O(g^2)$ the real-time Schwarzian with flux reduces to two statements: energy conservation, $\dot E_L=-\tfrac12 g\,\tfrac{\dd}{\dd t}\langle\OO\rangle$, with the boundary term~\eqref{eq:Bterm}, and the equilibrium relation $\langle H_L\rangle-E_0(T')=(\ell-1)u$ in the final state. Together they give a Schwarzian heat $Q_{\rm Sch}=\delta W_{\rm push}+u$. Table~\ref{tab:rtbudget} shows that the measured horizon flux falls short of it by $0.288u$, against the static $0.282u$; the $2\%$ difference is the uncertainty of the flux tail.
\begin{table}[t]
\centering
\begin{tabular}{@{}lc@{}}
\toprule
Quantity ($\tau_{\rm on}=0.048\beta$) & value [$u$]\\\midrule
boundary push $\delta W_{\rm push}$ & $3.03$\\
Schwarzian heat $Q_{\rm Sch}=\delta W_{\rm push}+u$ & $4.03$\\
horizon flux $\int T_{vv}$, measured & $3.738$\\
push $+\,0.718u$ (prediction for the flux) & $3.745$\\
$Q_{\rm Sch}-$flux (static dressing: $0.282$) & $0.288$\\\midrule
$T\Delta S_{\rm EH}$ at $\beta/\pi$ before the ramp centre & $0.28$\\
\phantom{$T\Delta S_{\rm EH}$} at $\beta/2\pi$ before & $0.77$\\
\phantom{$T\Delta S_{\rm EH}$} at the centre & $1.72$\\
\phantom{$T\Delta S_{\rm EH}$} at $\beta/\pi$ after & $3.31$\\\bottomrule
\end{tabular}
\caption{Real-time energy budget of the probe field for one opening, per side.}
\label{tab:rtbudget}
\end{table} The heat that the boundary particle registers therefore exceeds the energy that crosses the event horizon by the dressing, as the dilaton requires, and the gap is not carried by any flux.

\paragraph{AdS\texorpdfstring{$_2$}{2}--Vaidya history.}
In ingoing coordinates each universe can be written as
\begin{equation}
\dd s^2=-\big(r^2-\mu_a(v)\big)\,\dd v^2+2\,\dd v\,\dd r,\qquad \phi_a=\phi_r\,r,
\qquad M_a(v)=\frac{\phi_r}{16\pi G}\,\mu_a(v),
\label{eq:vaidya}
\end{equation}
which has $R=-2$ for every $\mu_a(v)$. The profile $\phi_a=\phi_r r$ is the null-flux form: it solves the JT equations only for purely ingoing matter, $T_{rr}=T_{vr}=0$. On the plateau the static cloud has radial pressure $p=T^r{}_r>0$, and the dilaton is $\phi_a=\phi_r r+\delta\phi(r)$ with $\delta\phi=-8\pi G\,r\int_r^\infty\dd r'\,p/r'^2$ (App.~\ref{app:bulk}); this dressing is what makes $\phi_h\neq\phi_rr_h$ and produces Eq.~\eqref{eq:dressing}. Equation~\eqref{eq:vaidya} describes the flux part of the history and omits this static dressing. JT gravity sourced by an ingoing null flux $T_{vv}$ is solved by Eq.~\eqref{eq:vaidya} with $\dd M_a/\dd v$ equal to the flux through the horizon region~\cite{AEMM}; horizon formation by a boundary source in open JT gravity is followed in real time in~\cite{Adachi}. In equilibrium $\mu_a=(2\pi T)^2$, and $M_a=E_0(T)-E_{\rm gs}$ by $\phi_r/8\pi G=\alpha_SN/J$. The junction therefore produces a Vaidya history,
\begin{equation}
\mu_a(v):\;(2\pi T_i)^2\;\longrightarrow\;(2\pi T_{\rm plateau})^2\;\longrightarrow\;(2\pi T_f)^2,
\end{equation}
with the plateau value fixed by Eqs.~\eqref{eq:Tad}--\eqref{eq:Tsud}. The transients are set by Eq.~\eqref{eq:fluxid} minus the build-up of the cloud, and relax at the quasinormal rate. The metric remains pure AdS$_2$. What changes is the dilaton, so the apparent horizon $r_h(v)=\sqrt{\mu(v)}$ and the event horizon move. The event horizon is teleological: during the plateau it already sits where it must to accommodate the later closing.

\section{Large-\texorpdfstring{$N$}{N} tests beyond the conformal limit}
\label{sec:largeN}

The bulk chain of Secs.~\ref{sec:flux}--\ref{sec:heat} was conformal, and it rests on two numbers, the logarithm $\ell$ and the heating ratio $\ell+1$. Before building the memory on them we test them, together with the cloud energy, against the large-$N$ Euclidean Schwinger--Dyson equations of the coupled model.
With independent disorder the self-energy is diagonal, $\Sigma_{LL}=J^2G_{LL}^3$, $\Sigma_{LR}=0$, and the link enters only the quadratic kernel:
\begin{equation}
\begin{pmatrix}G_{LL}&G_{LR}\\G_{RL}&G_{RR}\end{pmatrix}(i\omega_n)=
\begin{pmatrix}-i\omega_n-\Sigma(i\omega_n)& i g\\ -ig& -i\omega_n-\Sigma(i\omega_n)\end{pmatrix}^{-1}.
\label{eq:SD}
\end{equation}
We solve Eq.~\eqref{eq:SD} by iteration on $2^{12}$--$2^{17}$ Matsubara frequencies. We read off $\langle\OO\rangle/N=i\,G_{LR}(0^+)$, $\langle H_L\rangle/N=-\tfrac{J^2}{4}\int_0^\beta G_{LL}^4$, and the entropy of the two-sided system from $S(\beta)=N\ln2+\beta E-\int_0^\beta E\,\dd\beta'$, with $E$ the total energy; each side carries half of it, starting from $\tfrac N2\ln2$ at infinite temperature. Units are $J=1$.

\begin{figure}[t]
\centering
\includegraphics[width=0.62\linewidth]{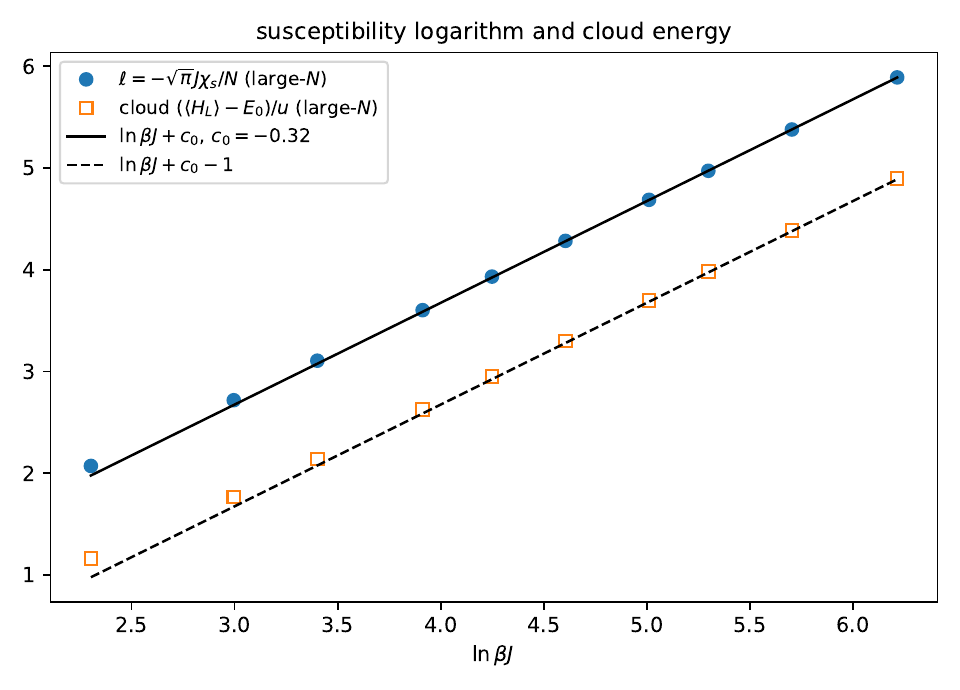}
\caption{The logarithm $\ell$ from the linear susceptibility (circles) and the cloud energy $(\langle H_L\rangle-E_0)/u$ (squares) at $g=0.005J$, from the large-$N$ equations. Lines: $\ln\beta J+c_0$ and $\ln\beta J+c_0-1$ with the fitted $c_0=-0.32$.}
\label{fig:largeN}
\end{figure}

\paragraph{The logarithm.} Figure~\ref{fig:largeN} shows $\ell\equiv-\sqrt\pi J\chi_s/N$ for $10\le\beta J\le500$. A fit over $\beta J=150$--$500$ gives slope $0.9997$ and $c_0=-0.32$. This confirms the coefficient $2b^2=1/\sqrt\pi$ of Eq.~\eqref{eq:F}. At $\beta J=50$, $\ell=3.60$.

\paragraph{The cloud.} The prediction $\langle H_L\rangle-E_0(T)=(\ell-1)u$, Eq.~\eqref{eq:HLeq}, is the boundary statement that the black hole carries $E_0(T)$ and the rest sits in the cloud. The large-$N$ values (squares) agree to $0.05u$ at $\beta J=20$ and to $0.005u$ at $\beta J=500$. The remainder falls off like $1/\beta J$, as a correction to the conformal limit should.

\paragraph{Heating ratio and memory.} Table~\ref{tab:largeN} lists the second-order coefficients $E_2/u$ and $TS_2/u$, and the ratio $\delta T_{\rm sud}/\delta T_{\rm ad}=E_2/TS_2$ that controls the memory, Eq.~\eqref{eq:equalW}. The conformal predictions are $E_2/u=-2(\ell+1)$, $TS_2/u=-2$ and ratio $\ell+1$. The large-$N$ values agree within $1$--$4\%$, and the agreement improves with $\beta J$. The memory rate in Eq.~\eqref{eq:equalW} is then $2\pi\,\delta T_{\rm ad}(g_A)\,(E_2/TS_2-2)$, so for an adiabatic B the measured coefficient that replaces $\ell-1$ is $2.68$ at $\beta J=50$ (conformal $2.60$).

\begin{table}[t]
\centering
\begin{tabular}{@{}ccccccc@{}}
\toprule
$\beta J$ & $\ell$ & $E_2/u$ & $-2(\ell+1)$ & $TS_2/u$ & $E_2/TS_2$ & $\ell+1$\\
\midrule
30 & 3.106 & $-8.14$ & $-8.21$ & $-1.93$ & 4.22 & 4.11\\
50 & 3.603 & $-9.16$ & $-9.21$ & $-1.96$ & 4.68 & 4.60\\
70 & 3.933 & $-9.83$ & $-9.87$ & $-1.97$ & 5.00 & 4.93\\
\bottomrule
\end{tabular}
\caption{Second-order thermodynamics of the coupled system from the large-$N$ equations at $g=0.01J$, compared with the conformal predictions of Eq.~\eqref{eq:S2E2}.}
\label{tab:largeN}
\end{table}

\paragraph{Where linear response fails.} Solving $S(T_f,g)=S(T_i,0)$ and $E(T_f,g)=E(T_i,0)$ exactly, without linearizing, gives $\delta T_{\rm sud}/\delta T_{\rm ad}=4.08$, $3.80$ and $3.50$ at $\beta J=50$ for $g/J=0.01$, $0.014$ and $0.02$. The linear value is $4.68$. The suppression is the heat-capacity effect of Eq.~\eqref{eq:window2}: a sudden opening heats each universe by $35\%$ at $g=0.01J$, $61\%$ at $g=0.014J$ and about $100\%$ at $g=0.02J$, against $9\%$, $16\%$ and $29\%$ for an adiabatic one. Beyond this window the black hole grows enough during the opening that $\ell$ and $C_v$ must be evaluated self-consistently along the Vaidya history. The heat capacity itself corresponds to $\alpha_S^{\rm eff}=0.0090$--$0.0094$ for $\beta J=30$--$80$, above the asymptotic $0.0071$.

\section{Boundary particles and displacement memory}
\label{sec:particle}

We now have the plateau temperatures and the energy split, and we turn to the question that motivated the paper. Does the boundary remember how the door was opened, even when the black holes do not?

\subsection{The boundary clock}

The physical boundary of each universe is a curve in AdS$_2$, the boundary particle, whose shape is the Schwarzian mode~\cite{MSY,KitaevSuh,KitaevSuh2}. Let $\varphi_a(t)$ be the Rindler time of universe $a$ as a function of the boundary time $t$, so that $\varphi_a=2\pi Tt$ in equilibrium and $\varphi_a'=\sqrt{\mu_a}$ along a slowly varying Vaidya history. Linearizing the Schwarzian charge $E=\CS[\tfrac12\varphi'^2-\Sch(\varphi,t)]$ about $\varphi=2\pi T_it+\delta\varphi$ gives
a kernel of unit weight relating $\delta\varphi'$ to $2\pi\,\delta T$; only this unit weight enters the integrated phase. Linearized about a fixed Rindler frame, the kernel comes out symmetric in time, because the frame is anchored to one horizon and so mixes in the teleological motion of the event horizon. The causal response is found instead from the exact boundary trajectory in Poincar\'e time. For an energy injected at $t=0$, which raises the temperature from $T_i$ to $T_f=T_i+\delta T$, continuity of $F$, $F'$ and $F''$ fixes
\begin{equation}
F(t)=\tanh(\pi T_it)\quad(t<0),\qquad F(t)=\frac{T_i}{T_f}\tanh(\pi T_ft)\quad(t>0),
\end{equation}
so that $\Sch(F,t)=-2\pi^2T_f^2$ after the injection, with no precursor before it. The straddling norm is $n(t,t')\propto[F'(t)F'(t')/(F(t)-F(t'))^2]^{2\Delta_\chi}$ with $2\Delta_\chi=\tfrac12$. For $t'\ll-\beta$, $F(t')\to-1$, and to first order in $\delta T$ its decay rate is
\begin{equation}
-\frac{\dd\ln n}{\dd t}=\pi T_i+\pi\,\delta T\,\big(1-e^{-2\pi T_it}\big)\qquad(t>0).
\label{eq:causal}
\end{equation}
The clock therefore relaxes causally to its new rate with response time $\tau_c=\beta/2\pi$, and a general history is the convolution of $\delta T$ with $e^{-t/\tau_c}/\tau_c$. Because this kernel has unit weight, the lag it produces at an opening is undone at the matching closing and drops out of the integrated phase. Equation~\eqref{eq:causal} agrees with the exact rate to $3\times10^{-4}$ of the shift for $\delta T/T=10^{-3}$, and it is the leading term of the real-time fit $\tau_c\simeq\beta/2\pi+0.70/J$ (App.~\ref{app:timing}).

\begin{claim}[Displacement memory of the boundary particle]\label{res:clock}
For two protocols $A,B$ that start in the same state and end at the same temperature,
\begin{equation}
\varphi_A(t)-\varphi_B(t)\;\xrightarrow{t\to\infty}\;\Theta_A-\Theta_B=2\pi\int\dd t\,\big[T_A(t)-T_B(t)\big].
\label{eq:clock}
\end{equation}
\end{claim}

The final black holes are identical, but the boundary particles have been displaced along the boundary by a protocol-dependent amount of Rindler time. This is the nearly-AdS$_2$ analogue of gravitational displacement memory~\cite{StromingerZhiboedov,Strominger}: a transient flux leaves no trace on the final geometry beyond its mass, yet it permanently shifts the clocks of asymptotic observers. Because the global $SL(2,\mathbb R)$ of JT gravity is a gauge redundancy~\cite{LinMaldacenaZhao}, a time translation of a single boundary trajectory is not observable. The shift $\Theta_A-\Theta_B$ is gauge invariant because it is relative: it compares the boundary trajectory before the protocol, at $t'$, with the trajectory after it, at $t$, and so changes the renormalized geodesic distance between $(t',z_c)$ and $(t,z_c)$ that the straddling correlator~\eqref{eq:ratio} probes. Its sharpest geometric form appears when each universe is purified in a thermofield double: the shift is then a permanent change $\Delta L_{\rm ER}=\Theta_A-\Theta_B$ in the renormalized length of the late-time Einstein--Rosen bridge to the purifier~\cite{HarlowJafferis,IliesiuMezeiSarosi}, equivalently a relative $SL(2,\mathbb R)$ transformation between the frames before and after the protocol. This is a bulk gravitational observable, not only a thermal bookkeeping device. It plays the role of a supertranslation in flat-space memory, with one difference worth stating. A flat-space burst leaves a shift fixed by its total radiated flux, independent of any waiting time, whereas Eq.~\eqref{eq:equalW} grows linearly with the plateau length $L$ at fixed total work. The record is therefore closer to a cumulative clock-rate (redshift) delay, an integrated proper-time difference accumulated while the two protocols sit at different temperatures, than to a burst-induced transition between vacua. On plateaus $\varphi_L=\varphi_R$ advances at $2\pi$ times the coupled temperature. Equation~\eqref{eq:clock} then needs only the plateau temperatures of Sec.~\ref{sec:split}, not the detailed split of energy during transients.

\subsection{Memory without work, and memory at equal work}

\emph{Adiabatic cycle.} Open slowly, hold the link for a time $L$ (between ramp midpoints), and close slowly. At $O(g^2)$ the cycle is reversible: $W=0$, the clouds dissolve, the horizons shrink back, and the final state is the initial one. Compared with never opening the link,
\begin{equation}
\Delta\Theta_{\rm cycle}=2\pi\,\delta T_{\rm ad}\,(L-\tau)=\frac{g^2\beta\,(L-\tau)}{8\pi^{3/2}\alpha_S},
\label{eq:cycle}
\end{equation}
where each $\tanh$ ramp contributes $-\tau/2$ because $\delta T\propto g(t)^2$ along it.

\emph{Equal work.} Compare (A) a sudden opening to $g_A$ with (B) an adiabatic opening to $g_B$, each followed after a time $L$ by the same sudden closing. The works are $W_A=-\chi_sg_A^2$ and $W_B=\tfrac12\chi_sg_B^2-\chi_sg_B^2=-\tfrac12\chi_sg_B^2$. They are equal for $g_B^2=2g_A^2$, and then both protocols end with identical black holes. The boundary particles still differ:
\begin{equation}
\Theta_A-\Theta_B=2\pi(\ell-1)\,\delta T_{\rm ad}(g_A)\,L=\frac{g_A^2\beta L}{8\pi^{3/2}\alpha_S}\big[\ln(\beta J)+c_0-1\big].
\label{eq:equalW}
\end{equation}
In bulk terms, protocol A spends the plateau with hotter, larger black holes and thinner clouds, and B with cooler black holes and thicker clouds. The boundary particle records the difference.

Here $L$ runs from A's opening to the common closing, and B's ramp is centred on A's opening; Eq.~\eqref{eq:equalW} holds for $L$ much longer than the ramp. During its ramp B is cooler than on its plateau, which adds an $L$-independent term. More generally, let B's plateau heating be $r_B$ times the adiabatic value, and let B be rescaled by $s=W_A/W_B$ to equal work in linear response. If B's temperature follows $g(t)^2$ during the ramp, then
\begin{equation}
\Theta_A-\Theta_B=2\pi\,\delta T_{\rm ad}(g_A)\Big[(\varrho-2s\,r_B)\,L+2s\,r_B\,\Lambda\Big],\qquad
\Lambda=\int\dd t\,\Big[\theta(t)-\frac{g_B(t)^2}{g_B^2}\Big],
\label{eq:equalWgen}
\end{equation}
with $\varrho=\delta T_{\rm sud}/\delta T_{\rm ad}$, equal to $\ell+1$ in the conformal limit. The ramp deficit is $\Lambda=\tau/2$ for a $\tanh$ ramp of width $\tau$ and $\Lambda=T_r/8$ for $g\propto\sin^2(\pi t/2T_r)$ over a length $T_r$, from $\int[(1+\tanh x)^2/4-\theta(x)]\,\dd x=-\tfrac12$ and $\int_0^1\sin^4(\pi v/2)\,\dd v=\tfrac38$. An adiabatic B has $r_B=s=1$, and for a $\tanh$ ramp the bracket of Eq.~\eqref{eq:equalW} becomes $(\ell-1)L+\tau$.

\emph{Size.} Take $\beta J=50$ and $g_A=0.005J$, inside the window~\eqref{eq:window2}. The large-$N$ thermodynamics of Sec.~\ref{sec:largeN} gives $\delta T_{\rm ad}=4.6\times10^{-4}J$ ($2.3\%$ of $T$) and $\delta T_{\rm sud}=2.2\times10^{-3}J$ ($11\%$), so $\varrho=4.68$. For a plateau $LJ=400$ and an adiabatic B, Eq.~\eqref{eq:equalW} with the measured coefficient $\varrho-2=2.68$ gives $\Theta_A-\Theta_B\approx3.1$, and the straddling-correlator ratio below is $e^{-0.78}\approx0.46$ in amplitude, an $O(1)$ effect. This estimate assumes a truly adiabatic ramp. The $T_r=4\beta$ ramp used in Sec.~\ref{sec:kb} heats about $50\%$ more than an adiabatic opening ($r_B=1.51$, $s=0.896$). The plateau coefficient $2.68$ then drops to $\varrho-2sr_B=1.97$, the ramp adds $2sr_B\Lambda=68/J$ to the bracket, and Eq.~\eqref{eq:equalWgen} gives $\Theta_A-\Theta_B\approx2.5$ at $LJ=400$ ($2.3$ from the plateau alone). The adiabatic cycle~\eqref{eq:cycle} gives $\Delta\Theta\approx1.2$. The phase is $O(N^0)$. Direct matter corrections at $O(g^2)$ are expected to be suppressed by $1/\beta J$ relative to it; at $\beta J=10$ the real-time test of Sec.~\ref{sec:kb} finds them at about $12\%$. Quantum fluctuations of the boundary particle are suppressed by $\beta J/N$.

\subsection{Where the coefficient comes from: push and Clausius heat}
\label{sec:budget}

Equation~\eqref{eq:equalW} uses plateau temperatures fixed by thermodynamics. Here we ask what moves the boundary particle. In the soft-mode description each Majorana transforms as $\chi_a(t)\to f_a'(t)^{1/4}\chi_a(f_a(t))$, so the link term $g\,\OO$ depends on the reparametrizations. With $f_L=t+\epsilon(t)$, a time reparametrization (on a plateau $\epsilon'=\delta T/T$), the quadratic Schwarzian Lagrangian is $\CS\,[2\pi^2T^2\epsilon'^2+\tfrac12\epsilon''^2]$. Its equation of motion with a source $F\epsilon$ gives
\begin{equation}
\frac{\dd\,\delta E_{\rm Sch}}{\dd t}=F_L,\qquad
F_L=\tfrac14\Big(\dot g\,\langle\OO\rangle-g\,\frac{\dd\langle\OO\rangle}{\dd t}\Big),
\label{eq:push}
\end{equation}
where $\delta E_{\rm Sch}=\CS[(2\pi T)^2\epsilon'-\epsilon''']$ and we used $\langle\partial_{t_L}\OO\rangle=\tfrac12\,\dd\langle\OO\rangle/\dd t$ by $L\leftrightarrow R$ symmetry. Compare the flux identity~\eqref{eq:fluxid}, $\dd\langle H_L\rangle/\dd t=-\tfrac12g\,\dd\langle\OO\rangle/\dd t$. During a sudden opening the push delivers exactly half of the injected energy at every moment, $\ell u$ in total. During an adiabatic opening, $\langle\OO\rangle=\chi_sg(t)$ and the push vanishes; its first correction is dissipative and falls off as $1/\tau$.

The push alone does not give the horizon masses of Sec.~\ref{sec:split}:
\begin{center}
\begin{tabular}{lcccc}
 & injected & push & black hole $\delta M_L$ & cloud\\\hline
sudden & $2\ell u$ & $\ell u$ & $(\ell+1)u$ & $(\ell-1)u$\\
adiabatic & $\ell u$ & $0$ & $u$ & $(\ell-1)u$
\end{tabular}
\end{center}
In both cases the matter receives the same energy, $\ell u$, and in both it ends with the same cloud, $(\ell-1)u$. The difference, $u$, reaches the horizon. It is the same for both protocols because it is a heat flow. The horizon is the thermal reservoir of the bulk matter, which is in the Hartle--Hawking state at its temperature. When the matter becomes correlated across the junction, its entropy falls by $S_2/2$ per side, and it must release heat $Q=-TS_2/2=u$ into the horizon. This is the Clausius relation $\delta M_L=T\,\delta S_0$ for the Schwarzian entropy, the statement below Eq.~\eqref{eq:Tad}, now read as an energy flow; in the bulk it is the generalized-entropy balance of Eq.~\eqref{eq:Sgen}. It has no counterpart in the push. In the bulk, $72\%$ of it, $0.718u$, crosses the horizon as matter energy, in the front and tail of Fig.~\ref{fig:rt}. The other $0.282u$ is the gravitational dressing of the horizon by the cloud, Eq.~\eqref{eq:dressing}. It comes from the temperature dependence of the spectrum, which a probe field in a fixed background does not see.

The memory coefficient therefore splits as
\begin{equation}
\ell-1=\underbrace{\ell}_{\text{push}}\;-\;\underbrace{1}_{\text{Clausius heat}}.
\label{eq:pushheat}
\end{equation}
Protocol A receives a push of $\ell u_A$ and protocol B none. Both receive heat, but B receives twice as much, because $g_B^2=2g_A^2$. The adiabatic cycle~\eqref{eq:cycle} is pure heat. Its memory is entirely the Clausius term, delivered on opening and returned on closing. A sudden closing runs the same budget in reverse. The $\dot g\langle\OO\rangle$ term of Eq.~\eqref{eq:push} gives an instantaneous push $\int F_L\,\dd t=-\tfrac14\chi_sg^2=+\ell u$, while the Clausius term switches off and returns $-u$ as the matter decorrelates. The black hole therefore gains $\delta M_L=(\ell-1)u$, which is exactly the energy of the dissolving cloud.

Why does the push~\eqref{eq:push} miss the Clausius heat? Equation~\eqref{eq:push} varies only the explicit dependence of the link term $g\,\OO$ on the reparametrization, through $f'^{1/4}$, and treats $\langle\OO\rangle$ as a given single-time expectation value. The $O(g^2)$ dynamics of the soft mode is governed instead by the bilocal action~\eqref{eq:Seff}, in which the correlators themselves depend on $f$. On a plateau, a slowly varying $\epsilon'=\delta T/T$ rescales the thermal circle, and the bilocal term evaluates to $\tfrac12\chi_s(T(1+\epsilon'))\,g^2$. Its response to $\epsilon'$ is therefore $\tfrac12T\partial_T\chi_s\,g^2=-TS_2=2u$, that is $u$ per side: exactly the Clausius heat. This term is local in $g(t)^2$, which is why it tracks $g(t)^2$ in real time with no measurable delay (App.~\ref{app:timing}). In the bulk it is the matter heat that crosses the horizon plus the static dilaton dressing. Equation~\eqref{eq:push} is thus the explicit-force part of the variation of~\eqref{eq:Seff}, and Eq.~\eqref{eq:pushheat} is the complete $O(g^2)$ result, not a mismatch between the soft-mode equation and thermodynamics.

The real-time data rule out the push alone. At $g=0.04J$ the push alone would leave the A plateau a fraction $1/(\ell+1)\approx\tfrac13$ short of its temperature rise. That would shift the clock rate by several percent, while the measured rates match coupled equilibrium to $0.6\%$ (Sec.~\ref{sec:kb}). The Clausius heat is therefore physical.

\subsection{How to read the memory}

The memory is invisible to one-time expectation values of observables linear in the state (energies, $\langle\OO\rangle$, equal-time correlators) and to correlators taken entirely after the protocol, which agree between the protocols at $O(g^2)$ in local equilibrium. It appears in correlators that straddle the protocol:
\begin{equation}
\frac{n_A(t,t')}{n_B(t,t')}=e^{-(\Theta_A-\Theta_B)/2},\qquad n(t,t')=\sum_{a=L,R}\Big|\tfrac1N\textstyle\sum_i\langle\chi^a_i(t)\chi^L_i(t')\rangle\Big|^2,
\label{eq:ratio}
\end{equation}
for $t'<$ opening, $t>$ closing and $t-t'\gg\beta$. The exponent is $2\Delta_\chi=\tfrac12$ because $n$ is quadratic in the correlator. The sum over $a$ matters. While the link is open, the boundary condition~\eqref{eq:bc} converts $L$ quanta into $R$ quanta at the boundary, and the conversion depends on $g(t)$, so it differs between protocols. In the eigenbasis of the link, $G_\pm=[-\omega-\Sigma(\omega)\pm g]^{-1}$, the norm is $\tfrac12(|G_+|^2+|G_-|^2)$, so it removes the $O(g^2)$ $L\leftrightarrow R$ leakage. It keeps the direct shift of the spectral poles, $\delta\omega\sim g^2/J$, which is smaller than the thermal clock shift $\delta T\sim g^2/(\alpha_ST)$ by a factor of order $\alpha_S/\beta J$; this is the direct matter correction, about $12\%$ at $\beta J=10$ and dominant, with the opposite sign, at $\beta J=2$ (Sec.~\ref{sec:kb}). $|\langle\chi^L\chi^L\rangle|^2$ alone does not remove the leakage, and in the real-time test it gives a protocol dependence of the opposite sign (Sec.~\ref{sec:kb}). In the bulk, the correlator is the propagation of a $\Delta=\tfrac14$ quantum between two points of the same boundary particle, whose Rindler separation has been changed by $\Theta$. This is consistent with the near-null result of the finite-size study~\cite{Vahedi2026SYK}: $\langle\OO\rangle$ is a one-time expectation value, and $N\le12$ has neither a window $\beta J\gg1$ nor a classical boundary particle.

\section{The memory in real time}
\label{sec:kb}

The memory was derived assuming that each plateau is in local equilibrium. Here we drop that assumption and ask three things of the full real-time dynamics: whether each plateau clock runs at its equilibrium rate, whether the equal-work memory freezes after the door closes, and when the heat reaches the clock. We solve the two-time Kadanoff--Baym equations for the two coupled systems at large $N$, starting from the decoupled thermal state; App.~\ref{app:kb} gives the solver and its convergence.

\begin{figure}[t]
\centering
\includegraphics[width=\linewidth]{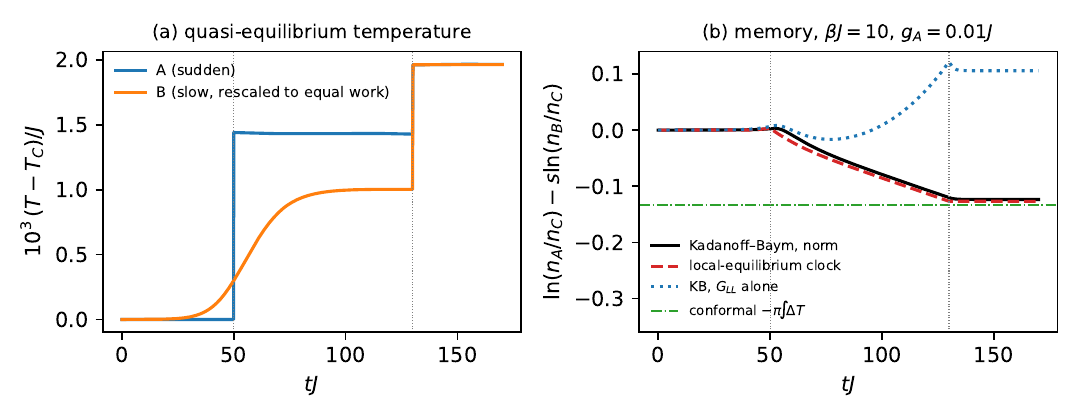}
\caption{Real-time Kadanoff--Baym test at $\beta J=10$, $g_A=0.01J$. (a) Plateau temperatures above the never-opened reference for the sudden (A) and slow (B, rescaled to equal work) protocols; dotted lines mark opening and closing. (b) The equal-work memory $M(t)$ from the norm $n$ (solid), the local-equilibrium clock prediction (dashed), the conformal value (dash-dotted), and the same combination built from $G_{LL}$ alone (dotted).}
\label{fig:kb}
\end{figure}

\paragraph{Protocols.} At $\beta J=10$ we compare (A) a sudden opening to $g_A=0.01J$ at $tJ=50$; (B) a $\tanh$ opening with $\tau J=20=2\beta J$ to $\sqrt2\,g_A$; and (C) no opening. A and B close suddenly at $tJ=130$. The $\tanh$ ramp is not fully adiabatic, and B does $11\%$ more work than A. In linear response, the deviation of B from C scales with $g_B^2$, so we rescale it by $s=W_A/W_B=0.898$. This is equivalent, to the $1\%$ nonlinearity at this amplitude, to protocol B at $g_B=1.34\,g_A$ with equal work. At $g=0.04J$ the response is $15\%$ nonlinear; at $g=0.01J$ the nonlinearity is about $1\%$. We read off the plateau temperatures from the conserved energy and the exact coupled thermodynamics. They are $\delta T_A=1.43\times10^{-3}J$ and $s\,\delta T_B=1.00\times10^{-3}J$ above C (Fig.~\ref{fig:kb}a).

\paragraph{The local clock.} On every plateau, $n(t,t')$ decays at $2\kappa(T,g)$, where $\kappa$ is the decay rate of the same norm in coupled equilibrium at the temperature fixed by the energy. At $g=0.04J$ the rates on the A and B plateaus and after closing agree with the equilibrium values to $0.6\%$ (App.~\ref{app:timing}). This is the identification of plateau clock rates with coupled-equilibrium temperatures assumed in Result~\ref{res:clock}. $G_{LL}$ alone decays at $0.212$ on the A plateau, because the link converts $L$ quanta to $R$.

\paragraph{The memory freezes.} After the link closes, the equal-work combination
\begin{equation}
M(t)=\ln\frac{n_A}{n_C}-s\,\ln\frac{n_B}{n_C}
\end{equation}
is constant to $4\times10^{-4}$ from $tJ=135$ to $170$, at $M=-0.1236$ (Fig.~\ref{fig:kb}b). The two systems have identical energies and temperatures, yet the straddling correlators differ by $e^{M/2}=0.940$ in amplitude, or $\Delta\Theta=-2M=0.247$ (defined through the conformal readout). This is the memory itself.

Its size agrees with the clock relation. Integrating $2\kappa(T(t),g(t))$ along each history gives $-0.1269$, within $2.6\%$. The remainder is not a thermalization lag, because lags cancel in this combination (Sec.~\ref{sec:budget}). It comes from the $0.5\%$-level offsets between the Kadanoff--Baym plateau rates and the tabulated equilibrium $\kappa$, which the equal-work difference amplifies. With the clock calibrated on the plateau and final rates of protocol A, the instantaneous clock gives $-0.1235$. The conformal formula~\eqref{eq:ratio} with $\Theta=2\pi\int T$ and the same temperature histories gives $-0.133$, which is $7\%$ high. Two finite-$\beta J$ effects nearly cancel here. The slope $\dd\kappa/\dd T=1.30$ is below the conformal $\pi/2$, which reduces the memory by $17\%$. The $O(g^2)$ change of $\kappa$ at fixed temperature, the direct matter correction, increases it by about $12\%$, consistent with $1/\beta J$. Using $G_{LL}$ alone gives $+0.106$, the opposite sign.

\paragraph{Linear growth with the plateau length.} We repeated the $\beta J=10$ protocols with plateaus $LJ=40$ and $120$ besides $80$, keeping B's ramp and rescaling each pair to equal work ($s=0.940$, $0.898$, $0.901$). Each $M$ freezes after closing to $1\times10^{-4}$, at $M=-0.0653$, $-0.1235$ and $-0.1781$ (for $LJ=80$ this reproduces the $-0.1236$ above to the freezing tolerance). A linear fit gives slope $-1.410\times10^{-3}J$ with residuals below $1.2\times10^{-3}$, and the local-equilibrium clock integral has the same slope. The intercept, $-0.0095$ ($-0.0127$ for the clock integral), is the $L$-independent ramp term of Eq.~\eqref{eq:equalWgen}, here measured directly in real time; it amounts to an effective shift of the plateau length by $6.8/J$ ($9.0/J$). The linear growth in $L$ predicted by Eq.~\eqref{eq:equalW} is thus confirmed without relying on a single-plateau subtraction.

This test confirms the clock relation~\eqref{eq:clock} and the readout~\eqref{eq:ratio}. It does not test the conformal value $\ell+1$ of the heating ratio, which enters Eq.~\eqref{eq:equalW}: the slow ramp is not adiabatic at $\tau=2\beta$, and $\beta J=10$ is far from the conformal regime. The ratio is tested in equilibrium in Sec.~\ref{sec:largeN}.

\paragraph{When the heat arrives.} The push and the Clausius heat of Sec.~\ref{sec:budget} reach the clock at different moments, so the instantaneous clock rate, $-\dd\ln n(t,t')/\dd t$ at fixed $t'$, can tell them apart. Appendix~\ref{app:timing} compares three models for the energy that sets the clock, each passed through one causal response $e^{-t/\tau_c}/\tau_c$ fitted on protocol A. Only the push-plus-heat model predicts the ramp of protocol B: its rms error is $1.5\%$ of the plateau shift, against $8$--$9\%$ for instantaneous thermalization and for boundary energy minus cloud. The data show that the clock responds to the push plus a step that follows $g(t)^2$ with no measurable delay. They cannot say how that step divides between the Clausius heat and the direct matter correction. Repeating the sudden protocol at $\beta J=5$, $10$ and $20$ gives a response time $\tau_c\simeq\beta/2\pi+0.70/J$, the thermal time plus a UV offset, Eq.~\eqref{eq:tauc}. These lags cancel in the equal-work combination, and all three models reproduce the measured $M$ to about $1\%$.

\paragraph{Closer to the conformal regime: $\beta J=50$.} We take $g_A=0.005J$, inside the window~\eqref{eq:window2}, and replace the $\tanh$ by a $\sin^2$ ramp of length $T_r=4\beta$ to $\sqrt2\,g_A$, centred on A's sudden opening; both close suddenly after a plateau $LJ=220$ measured from that point. At this temperature the solver needs a memory window and an initial state that is a fixed point of the discretized real-time equations to high accuracy, because the small heat capacity turns any mismatch into a large temperature error; App.~\ref{app:kb} describes both. We run at $J\delta t=0.07$ and $0.05$ and extrapolate. The plateau heating of the sudden opening matches the coupled thermodynamics to $0.2\%$, and the ramp is about $50\%$ hotter than an adiabatic opening; the diagnostics are collected in App.~\ref{app:kb}.

The equal-work memory again freezes after closing, to $1\times10^{-3}$ over the last $50/J$, at $M=-0.580$ ($J\delta t=0.07$) and $-0.625$ ($0.05$). Extrapolation in $\delta t^2$ gives $-0.671$, and linearly in the measured drift $-0.650$. The local-equilibrium clock integral built from the measured energies, extrapolated the same way to zero drift, is $-0.705$, so $M$ is $0.92$--$0.95$ of it; on the sudden plateau alone the rate shift is $0.95$ of the prediction from $\dd\kappa/\dd T$. The memory and its local-equilibrium size are thus confirmed at $\beta J=50$ to $5$--$8\%$, the extrapolation range. The conformal coefficient $\ell+1$ in Eq.~\eqref{eq:equalW} is still not tested independently in real time, because the plateau temperatures are inferred from conserved energies through the Euclidean thermodynamics, which already contains it.

The ramp-corrected relation~\eqref{eq:equalWgen} accounts for this run. We insert the measured B heating ($r_B=1.51$), the rescaling $s=0.896$, the $\sin^2$ deficit $\Lambda=T_r/8$ and the plateau length $LJ=220$, and convert the phase to $M$ with the large-$N$ slope $\dd\kappa/\dd T=1.51$ and the direct $O(g^2)$ shift of $\kappa$ at fixed temperature. This gives $M\simeq-0.709$, against $-0.705$ for the local-equilibrium clock integral built from the measured energies; without the ramp term it would give $-0.617$. The closed form with the measured ramp heating therefore reproduces the time integral to $1\%$, and the measured memory to $6$--$9\%$.

\paragraph{A high-temperature comparison.} A memory of this kind is not by itself a signature of holography: in any chaotic, thermalizing system two protocols that end with equal energy relax to the same thermal state, and once the straddling correlator reaches its asymptotic tail $e^{-2\kappa(T_f)t}$ the ratio $n_A/n_B$ must freeze. What is holographic is the coefficient: the conformal slope $\dd\kappa/\dd T\to\pi/2$ and the dominance of the thermal clock shift over the direct $O(g^2)$ matter shift. To see the second feature fail we ran the equal-work protocols at $\beta J=2$, where there is no Schwarzian regime, with $g_A=0.025J$ and $0.05J$. On the sudden plateau the rate shift scales as $g^2$ but has the opposite sign to heating, $\delta\kappa/g^2\simeq-7$ to $-12$ against $+7$ from the coupled-equilibrium temperature: the direct matter correction dominates there, whereas at $\beta J=10$ it is a $12\%$ correction to the thermal term. The equal-work combination had not frozen by the end of these runs, and its size did not scale as $g^2$; we attribute this to pre-asymptotic transients, since the straddling norm is not yet in its exponential tail at $\beta J=2$, and to $O(g^4)$ terms that spoil the linear-response rescaling $s=W_A/W_B$ at these amplitudes, not to an absence of memory. Pure $q=2$ is not a useful comparison, since it does not thermalize.

In summary, the real-time dynamics confirm the two dynamical assumptions behind Eq.~\eqref{eq:equalW}: plateau clocks run at their coupled-equilibrium rates, and the equal-work memory freezes once the door closes. The clock follows the push and a step that tracks $g(t)^2$ within one thermal time. The third ingredient, the conformal heating ratio $\ell+1$, is tested only in equilibrium (Sec.~\ref{sec:largeN}): the real-time runs take their plateau temperatures from the same Euclidean thermodynamics, and their slow ramps are not adiabatic.

\section{An entanglement memory: R\'enyi-2 mutual information}
\label{sec:renyi}

The clock memory of Secs.~\ref{sec:particle} and~\ref{sec:kb} belongs to the boundary particles and is read from correlators. The matter state across the door keeps a second, information-theoretic record of the protocol, carried by the correlations the link leaves between the two universes. (It is unrelated to the late-time revivals called entanglement memory in~\cite{Batista}.) The initial state $\rho_0=\rho_L\otimes\rho_R$ is mixed, so $S_2(L)$ alone is not an entanglement measure. We use the R\'enyi-2 mutual information
\begin{equation}
I_2=S_2(L)+S_2(R)-S_2(LR),\qquad S_2=-\ln\mathrm{Tr}\,\rho^2 .
\end{equation}
It vanishes initially, and $S_2(LR)$ is conserved under the unitary evolution, so $I_2(t)=\delta S_2(L)+\delta S_2(R)$. After the link closes, each side evolves unitarily on its own, so $\mathrm{Tr}\,\rho_L^2$ and $\mathrm{Tr}\,\rho_R^2$ are separately conserved. The final $I_2$ is therefore frozen exactly, not just asymptotically as the clock is.

\paragraph{Second-order formula.} The $O(g)$ term vanishes because $\mathrm{Tr}(\rho_R\chi^R)=0$. Since $\rho_L^2\propto e^{-2\beta H_L}$, the first replica of $L$ is the thermal state at $2\beta$. Expanding $\rho(t)$ to second order and keeping the flavour-diagonal terms that dominate at large $N$ gives
\begin{equation}
\frac{\delta S_2(L)}{N}=2\!\int\!\!\dd t_1\dd t_2\,g(t_1)g(t_2)\,\big[G_{2\beta}(t_{12})-G_{2\beta}(t_{12}-i\beta)\big]\,G_\beta(t_{12}),
\label{eq:S2formula}
\end{equation}
where $G_\beta(t)=\langle\chi(t)\chi(0)\rangle_\beta$ is the Wightman function of one SYK system. The same expansion gives the work, $W=\int\frac{\dd\Omega}{2\pi}|\hat g(\Omega)|^2\,\Omega\,\tilde S(\Omega)$, with $S(t)=N G_\beta(t)^2$. By particle--hole symmetry the kernel of \eqref{eq:S2formula} vanishes at $\Omega=0$, so a constant plateau makes no $I_2$ grow linearly in time. 

\begin{figure}[t]
\centering
\includegraphics[width=\linewidth]{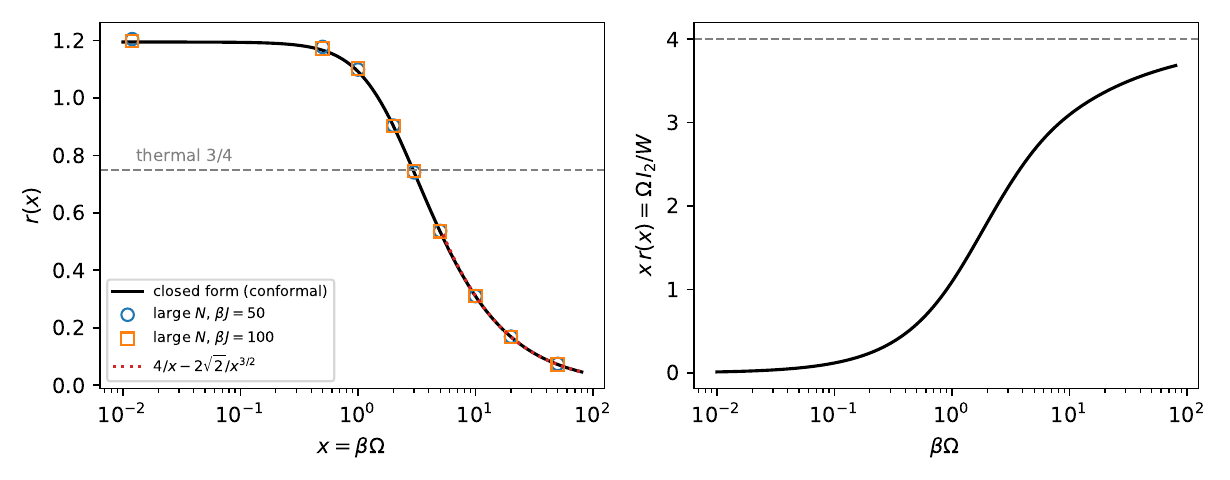}
\caption{Left: the kernel $r(\beta\Omega)$ of $I_2/W=\beta r$, closed form~\eqref{eq:rclosed} (line) against the large-$N$ kernels (symbols; the $\beta\Omega=0$ points are drawn at $0.012$). Dashed: thermal value $\tfrac34$. Dotted: high-frequency expansion. Right: $\Omega\,I_2/W\to4$.}
\label{fig:rkernel}
\end{figure}

\paragraph{A closed-form kernel.} The protocol dependence of $I_2$ at equal work is controlled by how much correlation each frequency of the drive creates per unit work. Frequency by frequency, the mutual information made per unit work is $I_2/W=\beta\,r(\beta\Omega)$. In the conformal limit the kernel of Eq.~\eqref{eq:S2formula} is elementary in time. With $x=\pi(t-i0)/2\beta$, the identities $\sinh(2x)=2\sinh x\cosh x$ and $\sinh(x-i\pi/2)=-i\cosh x$ give
\begin{equation}
G_{2\beta}(t)G_\beta(t)-G_{2\beta}(t-i\beta)G_\beta(t)=\frac{\pi b^2}{\beta J}\,\frac{\sqrt{\cosh x}-\sqrt{i\sinh x}}{i\sinh 2x}.
\end{equation}
The substitution $w=\tanh x$ turns its Fourier transform into Euler integrals. Let
\begin{equation}
\zeta=\tfrac34+\frac{i\beta\Omega}{\pi},\qquad P(w)=(1+w)^{\zeta-1}(1-w)^{1/2-\zeta},
\end{equation}
and
\begin{equation}
\begin{split}
Z_\zeta(c)=\int_{-1}^{1}\!\dd w\,\frac{P(w)}{(iw+0)^{c}}
={}&e^{-i\pi c/2}B\big(1-c,\tfrac32-\zeta\big)\,{}_2F_1\big(1-\zeta,1-c;\tfrac52-\zeta-c;-1\big)\\
&+e^{i\pi c/2}B(1-c,\zeta)\,{}_2F_1\big(\zeta-\tfrac12,1-c;1+\zeta-c;-1\big),
\end{split}
\end{equation}
with $Z_\zeta(1)$ defined by continuity in $c$. Then, with $F(x)=\tfrac{2}{\pi}[Z_\zeta(1)-Z_\zeta(\tfrac12)]$,
\begin{equation}
r(x)=\frac{\mathrm{Re}\,[F(x)+F(-x)]}{x\tanh(x/2)},\qquad x=\beta\Omega .
\label{eq:rclosed}
\end{equation}
This agrees with a direct numerical transform to $10^{-8}$ and with the large-$N$ kernels at $\beta J=50$ and $100$ to better than $0.5\%$ at all frequencies (Fig.~\ref{fig:rkernel}). It gives $r(0)=1.19497$ and, at high frequency,
\begin{equation}
r(x)=\frac4x-\frac{2\sqrt2}{x^{3/2}}+\dots,\qquad\text{so}\qquad \frac{I_2}{W}\;\to\;\frac{4}{\Omega}\quad(\Omega\gg T),
\end{equation}
independent of both $T$ and $J$. The reason is simple. For $\Omega\gg T$ the term $G_{2\beta}(t-i\beta)$ is exponentially suppressed and $G_{2\beta}(t)\to G_\beta(t)$, so, at this order, the work is spent on correlated $L$--$R$ Majorana pairs, roughly one per quantum $\Omega$. A thermal state at the new energy would give $dS_2/dE=\tfrac34\beta$ in the Schwarzian regime ($0.749\beta$ at $\beta J=50$). The kernel crosses this value at $\beta\Omega=2.938$. Work done below about $3T$ creates more L--R correlation than thermalization would, and work done above it creates less. The sudden-versus-ramp ordering at equal work therefore follows from one analytic function.

\paragraph{Protocol dependence at equal work.} For the protocols of Sec.~\ref{sec:kb}, $I_2/W$ takes the values below:
\begin{center}
\begin{tabular}{lccc}
 & sudden (A) & ramp (B) & B/A\\\hline
$\beta J=50$, ramp $4\beta$ & $28.2$ & $31.6$ & $1.12$\\
$\beta J=50$, ramp $6\beta$ & $28.2$ & $30.7$ & $1.09$\\
$\beta J=10$ & $8.19$ & $8.98$ & $1.10$
\end{tabular}
\end{center}
At equal work and with identical final black holes, the ramped opening leaves $9$--$12\%$ more R\'enyi-2 mutual information between the universes than the sudden one. The two final states therefore have identical black holes and identical one-copy observables, but are not identical states. This is an entanglement counterpart of the clock memory. Unlike the clock, it needs no local-equilibrium assumption, because $I_2$ is conserved exactly after closing. The values lie within the window~\eqref{eq:window2}, where \eqref{eq:S2formula} is the leading term.

\paragraph{Beyond the window.} Outside the window~\eqref{eq:window2} we solved the full large-$N$ equations on the two-replica swap contour at $\beta J=10$ (App.~\ref{app:kb}). Up to about twice the work at the window edge, the ramp still leaves $10$--$15\%$ more $I_2$ than the sudden opening at equal work; at stronger coupling the ordering appears to reverse. The calibration of this solver differs by about $5\%$ between the protocols, so these values are qualitative. The freezing after closing is unchanged, because it relies only on unitarity.

\paragraph{Replica-off-diagonal saddles.} Replica-off-diagonal saddles of the type found in~\cite{BSSVL} dominate only when the replica-diagonal contribution vanishes. Here it is $O(N)$. Moreover, no fermion is periodic on our contour: $L$ is antiperiodic around the doubled loop and $R$ around each replica. There is therefore no zero mode for an off-diagonal self-energy to pair. A direct search, seeding the cross-replica propagator at up to the size of the diagonal one, relaxed every seed to the replica-diagonal solution to $10^{-5}$ (App.~\ref{app:kb}). 

\paragraph{Bulk reading.} At this order the replica geometry of $L$ is the smooth JT disk with boundary length $2\beta$, since $\mathrm{Tr}\,\rho_L^2=Z(2\beta)/Z(\beta)^2$, and each $R$ replica is a disk of length $\beta$. The two $L$ replicas are thus glued into a single connected disk, the replica-connected (swap) geometry for $L$. What is absent is any replica wormhole connecting the two $R$ disks, which would require an off-diagonal $G_R^{12}$, and any spacetime wormhole connecting $L$ and $R$. Because the saddle is stationary, dilaton backreaction enters only at higher order. Eq.~\eqref{eq:S2formula} is therefore the exchange of the $\Delta=\tfrac14$ bulk matter between the $2\beta$ disk and the two $\beta$ disks through the double-trace condition~\eqref{eq:bc}, along the real-time folds, and $r(\beta\Omega)$ is a property of that field alone. The memory in $I_2$ lives in the bulk matter state across the door at infinity, not in any geometric connection.

\section{Below the gap: a strong junction without a transition}\label{sec:gap}

Everything so far assumed a weak link, $g^2\ll TJ$. We now follow the junction below the scale $g^2/J$, where the link is no longer a small perturbation, to see where the memory picture ends. The equilibrium facts used here are not new: the map of independent-disorder coupled SYK to the Kourkoulou--Maldacena mass-deformed model, the gap $3.879\,g^2/J$ and the absence of a Hawking--Page-like transition are in~\cite{KourkoulouMaldacena,NosakaNumasawa,NN2019}. Our contribution is to verify that the junction flows to that gapped phase without an induced Maldacena--Qi wormhole, and to identify the intermediate-$g$ exponent of~\cite{Vahedi2026SYK} as a crossover. At $O(g^2)$ and $T\gg g^2/J$ the two universes stay disconnected. One might expect that at lower temperature the $O(g)$ cloud correlation $\langle\chi^L\chi^R\rangle$ would act as an induced Maldacena--Qi coupling $\mu_{\rm ind}\propto g^2\ell/J$. That would give $E_{\rm gap}\propto\mu_{\rm ind}^{2/3}\sim g^{4/3}$ and a connected throat. The large-$N$ equations rule this out.

\begin{figure}[t]
\centering
\includegraphics[width=0.62\linewidth]{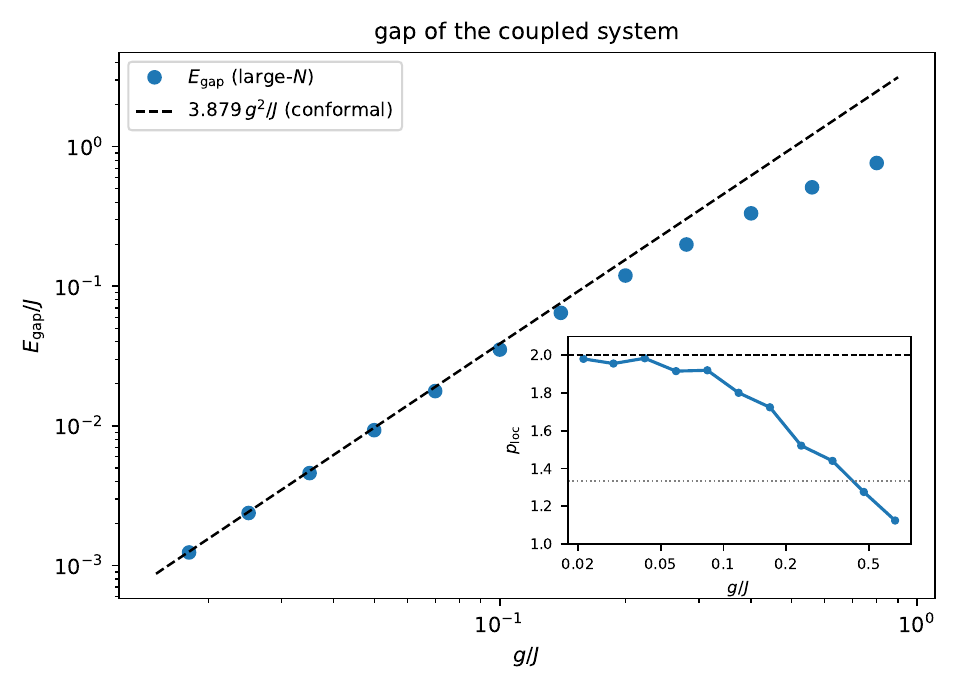}
\caption{Gap of the coupled system from the exponential decay of $G_{LL}(\tau)$ at $T\ll E_{\rm gap}$, from large-$N$ solutions converged to a relative residual below $10^{-12}$. Dashed: the conformal value $3.879\,g^2/J$, Eq.~\eqref{eq:EgapKM}. Inset: local exponent $p_{\rm loc}=\dd\ln E_{\rm gap}/\dd\ln g$; dotted line at $4/3$.}
\label{fig:gap}
\end{figure}

Figure~\ref{fig:gap} shows the gap, read off from $G_{LL}(\tau)\propto e^{-E_{\rm gap}\tau}$ at $T\ll E_{\rm gap}$, for $0.018\le g/J\le0.8$. Every solution is converged to a relative residual below $10^{-12}$, and doubling the grid changes $E_{\rm gap}/g^2$ by less than $10^{-6}$ (App.~\ref{app:euclid}). At small coupling $E_{\rm gap}/g^2$ rises to $3.83/J$ at $g=0.018J$. Linear and quadratic extrapolations in $g$ give $3.80$--$3.89/J$ when two to four of the smallest couplings with $g\ge0.035J$ are used, and $3.87$--$3.96/J$ when $g=0.025J$ and $0.018J$ are included. This is consistent with the conformal value below to about $2\%$. The local exponent rises from $1.1$ at $g\simeq0.7J$ to $1.96$--$1.98$ for $g\lesssim0.04J$, with no plateau near $4/3$. This behaviour is known. With independent disorder the large-$N$ equations~\eqref{eq:SD} coincide with those of a single SYK model with the Kourkoulou--Maldacena mass term~\cite{KourkoulouMaldacena}, as noted in~\cite{NosakaNumasawa}, and the conformal limit of that model gives~\cite{NN2019}
\begin{equation}
E_{\rm gap}=\frac{\sqrt\pi}{4}\,\frac{\Gamma(\frac14)^2}{\Gamma(\frac34)^2}\,\frac{g^2}{J}=3.879\,\frac{g^2}{J}
\label{eq:EgapKM}
\end{equation}
for $q=4$ in our normalization. The $\mu^{q/(q-2)}=\mu^2$ law for imperfectly correlated disorder~\cite{NosakaNumasawa} is the same statement. In the window $g/J\simeq0.2$--$0.4$ the local exponent is $1.44$--$1.52$. This matches the local exponent $1.5$--$1.6$ found from the large-$N$ Euclidean equations at $g/J=0.15$--$0.3$ in~\cite{Vahedi2026SYK}, so that value was a crossover exponent, not an asymptotic one. (The companion quotes $E_{\rm gap}=0.125J$ at $g=0.2J$; the converged solution here gives $0.119J$.)

The soft-mode action at $O(g^2)$ in the decoupled phase is
\begin{equation}
S_{\rm eff}[f_L,f_R]=\sum_aS_{\rm Sch}[f_a]-\frac N2\iint\dd\tau\,\dd\tau'\,g(\tau)g(\tau')\,G_{f_L}(\tau,\tau')\,G_{f_R}(\tau,\tau'),
\label{eq:Seff}
\end{equation}
with $G_f=bJ^{-1/2}[f'(\tau)f'(\tau')]^{1/4}|f(\tau)-f(\tau')|^{-1/2}\sgn(\tau-\tau')$. In bulk terms it is a bilocal coupling of the two boundary particles mediated by matter that crosses the junction. It contains no $O(g)$ term, which is the boundary statement that the universes are not connected at this order.

In the bulk, the double-trace coupling has dimension $\tfrac12$, so its dimensionless strength at scale $E$ is $\hat g(E)=g/\sqrt{JE}$. It reaches $O(1)$ at $E\sim g^2/J$, the scale of the gap and of the coherence scale of~\cite{SongJianBalents}. Below it, the boundary condition~\eqref{eq:bc} is no longer a small perturbation. The door at infinity is fully open, and the low-energy states are strongly $L$--$R$ correlated: at $T\ll E_{\rm gap}$ the converged solutions give $-\langle\OO\rangle/N=0.18$, $0.28$, $0.39$ and $0.46$ for $g/J=0.05$, $0.1$, $0.2$ and $0.4$. These values are close to the logarithmic susceptibility cut off at the gap, $\langle\OO\rangle/Ng\approx-[\ln(J/E_{\rm gap})+1.6]/\sqrt\pi$. Nothing here requires a geometric throat. The effective action~\eqref{eq:Seff} has no $O(g)$ term that could couple the two Schwarzian modes directly, which is what produces the $\mu^{2/3}$ law in~\cite{MaldacenaQi}, and the gap is set by the matter sector, not by the boundary gravitons. Whether the strongly correlated low-temperature state has a geometric description at all, perhaps as two universes sharing a transparent boundary in the spirit of~\cite{AndersonParrikarSoni}, is left open. The large-$N$ data show only that it is not the Maldacena--Qi wormhole and that it is reached without a phase transition.

\paragraph{No phase transition.} The absence of a Hawking--Page-like transition in the mass-deformed model, and for sufficiently weakly correlated disorder, was found in~\cite{NN2019,NosakaNumasawa}. We confirm it directly by testing for hysteresis. At fixed $g/J=0.1$, $0.2$ and $0.4$ and thirteen temperatures with $10\le\beta J\le480$, we solved the Euclidean Schwinger--Dyson equations twice, once from the decoupled solution and once from a strongly coupled one (the $g/J=0.5$ solution at the same temperature). Every solution is converged to a relative residual below $10^{-11}$ (App.~\ref{app:euclid}), and the two starts agree in $E$ and $\langle\OO\rangle$ to better than $10^{-10}$: there is a single branch and no metastable state. As a control, the same scan with shared disorder, the Maldacena--Qi model~\cite{MaldacenaQi,NN2020} at $\mu=0.05\,J$, gives two distinct converged solutions for $50\le\beta J\le75$: a black-hole branch from the decoupled start and a gapped branch with $-\langle\OO\rangle/N\simeq0.28$ from the coupled start. For $\beta J\le45$ and $\beta J\ge80$ the two starts coincide. The procedure therefore detects a first-order transition, with its coexistence region, where one exists.

\paragraph{Relation to baby universes and replica wormholes.} Closed ``baby'' universes have been built in coupled SYK with a Maldacena--Qi coupling and a heavy operator insertion~\cite{SSVL}, and analysed in the double-scaled limit and at finite $\lambda$~\cite{SontagVerlinde,Sontag}, where a first-order transition between black-hole and thermal-AdS phases supports the closed universe. In a single SYK model, the variance of the thermal one-point function of a heavy Majorana string $\psi_W$ of size $w\propto N$ is dominated by a replica-connected saddle, a double trumpet~\cite{BSSVL}. There the string makes its $w$ fermions periodic, and only an off-diagonal self-energy between the two replicas lifts their zero modes, because the mean one-point function vanishes. The wormhole is suppressed by an entropy $e^{-S_w}$ of the operator. Our setting differs on each count. The link is a light bilinear ($\Delta_\OO=\tfrac12$) that leaves the spin structure antiperiodic. The two universes have independent couplings, so the disorder average creates no $L$--$R$ bilocal, and $G_{LR}$ arises only through $g$. The cross-universe one-point function $\langle\OO\rangle$ is $O(g)$ and nonzero on average. The absence of an induced wormhole found above therefore refers to the leading single-trace saddle, and is not in tension with~\cite{BSSVL}.

\section{Summary and discussion}\label{sec:limits}
We asked whether a nearly-AdS$_2$ black hole can remember how it was heated. For two SYK systems with independent disorder the answer is yes, and the bulk shows why. The link is a door at infinity between two disconnected universes. Its work is shared between the horizons and a bound cloud, and for a probe fermion of dimension $\tfrac14$ a fraction $\Gamma(\tfrac34)^4/\pi$ of the heat arrives as infalling matter and grows the horizon area, the rest being a static dressing that keeps the generalized entropy fixed in a slow opening. At equal work the black holes forget the protocol, but the boundary particles do not. They keep a relative Rindler shift that grows with the time the door is open; its coefficient is a push minus a Clausius heat. The same protocols leave a frozen difference in the R\'enyi-2 mutual information. At strong coupling the junction is gapped, with no transition, and it is not the Maldacena--Qi wormhole.

\paragraph{Relation to earlier work.} Relative to the eternal traversable wormhole and its driven, teleportation and cooling variants~\cite{MaldacenaQi,LenskyQi,GaoJafferis,MaldacenaMilekhin,Berenguer,DrivenCSYK}, there is no shared disorder and no connected geometry here: the two universes are joined only by a cross-universe double-trace condition, and the strong junction it produces is gapped without being a Maldacena--Qi wormhole. Relative to SYK quench and bath studies~\cite{Eberlein,ChenZhaiZhang,Zhang2019,AMS,LoyLouw,AkhtarQi}, the record found here is a non-decaying displacement of the boundary particle at equal work, with a coefficient that we derive, decompose into a push and a Clausius heat, and test in real time. Relative to the companion boundary study~\cite{Vahedi2026SYK}, which found the entanglement entropy, $\langle\OO\rangle$ and a scrambling diagnostic nearly protocol-independent at equal work for $N\le12$, we identify where the memory lives, in straddling correlators and in the R\'enyi-2 mutual information, and why small systems miss it. Table~\ref{tab:status} lists each claim, how it is established, and to what accuracy.
\begin{table}[h]
\centering\small
\begin{tabular}{>{\raggedright\arraybackslash}p{0.36\linewidth}>{\raggedright\arraybackslash}p{0.34\linewidth}>{\raggedright\arraybackslash}p{0.21\linewidth}}
\toprule
Claim & Status & Accuracy\\\midrule
Flux identity, Eq.~\eqref{eq:fluxid} & derived & identity\\
Logarithm $2b^2=1/\sqrt\pi$ in $\chi_s$ & large-$N$ & slope $0.9997$\\
Cloud energy $(\ell-1)u$, Eq.~\eqref{eq:HLeq} & conformal; large-$N$ & $0.005u$ at $\beta J=500$\\
Heating ratio $\ell+1$ & derived (conformal); large-$N$ equilibrium & $1$--$4\%$\\
Matter share $\Gamma(\tfrac34)^4/\pi$, dressing $0.282u$, $\delta S_{\rm gen}=0$ & closed form (proved) in JT with free $\Delta=\tfrac14$ matter; real-time flux & $10^{-6}$; $2\%$\\
Causal clock response, $\tau_c=\beta/2\pi$ & Schwarzian; Kadanoff--Baym fit & $6\%$ (plus $0.70/J$)\\
$X=\varepsilon_h/\Delta_\OO$ for $0<\Delta<\tfrac12$, Eq.~\eqref{eq:XDclosed} & closed form (proved) in JT with free matter & $10^{-15}$\\
Clock and memory, $\beta J=10$ & Kadanoff--Baym & $2.6\%$\\
Memory linear in $L$, $\beta J=10$ & Kadanoff--Baym, three plateaus & residual $10^{-3}$\\
Memory, $\beta J=50$ & Kadanoff--Baym, $\delta t\to0$ & $5$--$8\%$\\
Ramp-corrected Eq.~\eqref{eq:equalWgen}, $\beta J=50$ & closed form with measured ramp heating & $1\%$ (clock integral)\\
$\ell+1$ in real time & derived (conformal), equilibrium-tested & not tested in real time\\
R\'enyi-2 memory & closed form at $O(g^2)$; swap contour at $\beta J=10$ & kernel $10^{-8}$\\
Gap $3.879\,g^2/J$, no transition & Kourkoulou--Maldacena; converged large-$N$; hysteresis with control & $2\%$\\
Quantum which-protocol overlap, Eq.~\eqref{eq:qmem} & exact in the Schwarzian; interpretation preliminary (outlook) & preliminary\\\bottomrule
\end{tabular}
\caption{Status of the main results.}
\label{tab:status}
\end{table}

\paragraph{Testable predictions.} At fixed $\beta J$ and for slow ramps, the equal-work memory is linear in the plateau length $L$ and in $g_A^2$, up to the $L$-independent ramp term of Eq.~\eqref{eq:equalWgen}, and it is independent of $N$ at large $N$. Its coefficient grows as $\ln\beta J$ at low temperature, through the heating ratio $\ell+1$. The straddling correlators of Eq.~\eqref{eq:ratio} change by $e^{-(\Theta_A-\Theta_B)/2}$, whereas one-time expectation values and correlators taken entirely after the protocol agree at $O(g^2)$; quantities nonlinear in the state, such as the R\'enyi-2 mutual information of Sec.~\ref{sec:renyi}, record the protocol as well. Each of these can be checked in a large-$N$ real-time solution, or in a quantum simulation of coupled SYK clusters, without reference to the bulk.

\paragraph{Limitations.} The bulk stress tensor is that of a probe Dirac field in a fixed background; the gravitational part of the heat is obtained separately from the dilaton. The real-time tests infer plateau temperatures from conserved energies through the Euclidean thermodynamics, so they test the clock and the readout but not the conformal coefficient independently. Reading the plateau temperature directly from the fluctuation--dissipation ratio of $G_{LL}$ was not decisive at $\beta J=10$: the $O(g^2)$ leakage into $R$ and the finite plateau bias it at the level of the effect, and a clean test needs the eigenbasis propagators $G_\pm$ on longer plateaus. The slow ramps used in real time are not adiabatic; Eq.~\eqref{eq:equalWgen} accounts for this with the measured ramp heating rather than predicting it. Beyond $O(g^2)$, the R\'enyi-2 memory has been computed only at $\beta J=10$, at one time step and three amplitudes. The quantum which-protocol estimate of Sec.~\ref{sec:outlook} is preliminary.

\section{Outlook}\label{sec:outlook}
We close with the directions that would test or extend the results most directly.

\begin{enumerate}[leftmargin=*]
\item \emph{Real time at larger $\beta J$.} At $\beta J=50$ the windowed solver reproduces the local-equilibrium memory to $5$--$8\%$ (Sec.~\ref{sec:kb}). A higher-order time stepper, or the full contour with its Matsubara branch, and ramps $T_r\gg4\beta$ would test the conformal coefficient in Eq.~\eqref{eq:equalW}, the Vaidya transients and the flux~\eqref{eq:Esud} in real time.
\item \emph{The Schwarzian side of the dressing.} The boundary term, $-\tfrac12 g\langle\OO\rangle$, follows from the symplectic flux, the static dressing is derived in closed form, and the event-horizon history is computed. The real-time closure, Schwarzian heat minus horizon flux, gives $0.288u$ against $0.282u$, limited by the flux tail. A direct solution of the boundary-particle equations beyond $O(g^2)$ remains open. Eq.~\eqref{eq:Xeh} is derived in closed form, and its factor $2$ equals $1/\Delta_\OO$ for every $\Delta$ tested (Eq.~\eqref{eq:XehD}). The Ward identity behind this factor remains to be derived.
\item \emph{Asymmetric junctions.} With $J_L\neq J_R$ or unequal temperatures, the relative mode $\varphi_L-\varphi_R$ is excited. Energy then flows net from one universe to the other through the boundary, and the memory appears directly in $G_{LR}$.
\item \emph{Strong junction.} Describe the gapped state below $E_{\rm gap}\simeq3.88g^2/J$, Eq.~\eqref{eq:EgapKM}, in the bulk, as the scale where $\hat g(E)=g/\sqrt{JE}$ becomes of order one.
\item \emph{Beyond linear response.} Outside the window~\eqref{eq:window2}, solve the coupled Vaidya--cloud problem self-consistently and compare with the large-$N$ heating ratios of Sec.~\ref{sec:largeN}.
\item \emph{Entanglement beyond $O(g^2)$.} Extend the swap-contour solution of Sec.~\ref{sec:renyi} to $\beta J=50$ and into the strong junction, with more amplitudes and a time-step extrapolation, and identify the replica geometry once backreaction enters. Replace R\'enyi-2 by the von Neumann mutual information.
\item \emph{Operator growth.} With independent disorder the connected $\langle\OO\OO\rangle$ is a bubble of dressed propagators, and its Lanczos slope~\cite{Parker,MVW} changes in equilibrium only at $O(g^2/J)$, $\delta\alpha\simeq0.06\,g^2/J$ at $\beta J=10$, the shift of a slightly hotter state. A complexity memory, if there is one, would have to come from the transient push; a Krylov calculation along the protocol is open.
\item \emph{A quantum memory.} Run protocols A and B in superposition, conditioned on a control qubit, with each universe purified in a thermofield double. Since the final black holes are identical, the clock part of the record is a boundary time shift $\Delta t=\beta\,\Delta\Theta/2\pi$, which in the bulk is a shift $\Delta L_{\rm ER}=\Delta\Theta$ of the length of the late-time Einstein--Rosen bridge to the purifier~\cite{HarlowJafferis,IliesiuMezeiSarosi}. The qubit's residual coherence would then contain, per universe, the factor $Z(\beta+i\Delta t)/Z(\beta)$, the disconnected part of a spectral form factor~\cite{Cotler}. The one-loop exactness of the Schwarzian~\cite{StanfordWitten,BagretsAltlandKamenev,MertensTuriaciVerlinde} fixes it:
\begin{equation}
|F_{\rm clock}|^2=(1+x^2)^{-3/2}\exp\!\Big[-\frac{C_v\,\Delta\Theta^2}{4\pi^2(1+x^2)}\Big],\qquad x=\frac{\Delta\Theta}{2\pi},
\label{eq:qmem}
\end{equation}
with $C_v$ the heat capacity of one universe. The matter fields record the protocol as well, through a Loschmidt echo whose leading term grows only linearly in the plateau length, $(\delta g)^2L\,S_\OO(0)$ with $\delta g=g_B-g_A$ and $S_\OO(0)=\sqrt\pi N/2J$, while the exponent of Eq.~\eqref{eq:qmem} grows as $g^4L^2$ until $x\sim1$. At $\beta J=50$ and $g_A=0.005J$, with the large-$N$ $\delta T_{\rm ad}$ and heat capacity, $\Delta\Theta\approx3.1$ at $LJ=400$ for an adiabatic B and $2.5$ for the ramp of Sec.~\ref{sec:kb}. Counting both universes, each of which contributes a factor $|F_{\rm clock}|^2$, the clock exponent then overtakes the matter echo at $LJ\approx170$ for an adiabatic B ($LJ\approx125$ with the asymptotic Schwarzian $\delta T_{\rm ad}$ and $\alpha_S$) and at $LJ\approx130$ for the ramp. Both exponents are $O(N)$, so the overlap is $e^{-O(N)}$ at large $N$ either way; the crossover concerns which part of the record dominates, not whether the overlap is small. Beyond it the which-protocol record would be predominantly gravitational, until the clock exponent saturates at $C_v$ for $LJ$ of a few thousand. A doubled-contour Kadanoff--Baym computation of the full echo would test this. These estimates are preliminary: the matter echo is kept at its leading cumulant with the $g=0$ correlator, the ramp segments and the connected (ramp) contribution to the form factor~\cite{Cotler,SaadShenkerStanford} are ignored, $\Delta\Theta$ is the conformal value, the clock and matter factors are assumed to factorize, and the Schwarzian treatment requires $N\gg\beta J$. Beyond the leading cumulant there is a further effect: evolution under two different unitaries $U_A\neq U_B$ in a chaotic system drives the microscopic states toward orthogonality at the scrambling or decoherence rate, which may compete with, or overwhelm, the disconnected Schwarzian form factor before $LJ\sim170$.
\end{enumerate}

\appendix
\section{Bulk stress tensor: method and checks}\label{app:bulk}
\paragraph{Conventions.} We work on the Euclidean Poincar\'e half plane, $\dd s^2=(\dd z^2+\dd x^2)/z^2$, with the orthonormal frame $e^{\hat z}=\dd z/z$, $e^{\hat x}=\dd x/z$ and a real two-component (Majorana) basis in which $\gamma^{\hat z}$ and $\gamma^{\hat x}$ are real symmetric Pauli matrices. The radial chirality projectors are $P_\pm=\tfrac12(1\pm\gamma^{\hat z})$, so that $e_\pm$ in Eq.~\eqref{eq:asym} are the eigenspinors of $\gamma^{\hat z}$, and, as in Eq.~\eqref{eq:asym}, the $z^{1-\Delta}$ source sits in $P_+$ and the $z^{\Delta}$ response in $P_-$: since $\gamma^{\hat x}$ anticommutes with $\gamma^{\hat z}$, the kernel below maps a $P_+$ boundary spinor into $P_-$ at order $z^{1/4}$. The spinor bulk-to-boundary propagator is
\begin{equation}
K(z,x;x')=C^{1/2}\,z^{1/4}\,\frac{z\,\gamma^{\hat z}+(x-x')\,\gamma^{\hat x}}{\big(z^2+(x-x')^2\big)^{3/4}}\,P_+ ,
\end{equation}
whose two components are $\propto(z,\,x-x')$. The thermal state with $\beta=2\pi$ is obtained by parametrizing the boundary line as $x'=\tan(\theta/2)$, so that $\theta\in(-\pi,\pi)$ is the thermal circle; the boundary operator then picks up the conformal factor $\big[(1+x'^2)/2\big]^{\Delta}$, and the bulk point is taken on the static slice $x=0$, with $z=\tanh(\rho/2)$ and $\rho$ the proper distance from the bifurcation point at $z=1$. The convolution~\eqref{eq:dS} over $\theta$ uses the exact Fourier coefficients of the antiperiodic $G_\beta$. The Killing energy density is read from the symmetrized, point-split stress tensor $T_{\hat\mu\hat\nu}=\tfrac12\bar\psi\gamma_{(\hat\mu}\overleftrightarrow{\nabla}_{\hat\nu)}\psi$ with its $g=0$ value subtracted, continued by $T_{tt}=-T^E_{\tau\tau}$. The spin connection cancels identically in this component: in two dimensions $\{\gamma_{\hat0},\Sigma_{\hat0\hat1}\}=0$, so the connection term drops out of the symmetrized $T_{tt}$.

\paragraph{Static profile.} In the static calculation of Sec.~\ref{sec:cloud} we point-split the Dirac stress tensor as above. Then we integrate the Killing energy density along the static slice from the bifurcation point to a radial cutoff $z_c$. The convolution over the thermal circle uses the exact Fourier coefficients of $G_\beta$ on $2^{18}$ points.

\paragraph{Boundary term.} The coefficient $\gamma_B=\tfrac12$ of the boundary term $B_a=\langle H_a\rangle-E^K_a=-\gamma_Bg\langle\OO\rangle$, Eq.~\eqref{eq:Bterm}, was checked against the real-time evolution. During a ramp, $\langle\OO\rangle$ departs from its adiabatic value $g(t)^2\langle\OO\rangle_{\rm eq}$, so the boundary term changes the predicted bulk energy at each instant. We compare the bulk Killing energy, $\int\dd\rho\,[\varepsilon(\rho,t)-g(t)^2\varepsilon_{\rm st}(\rho)]$, which is finite, with $E_L(t)-B_L(t)=E_L(t)+\gamma_Bg\langle\OO\rangle(t)$ minus the same adiabatic subtraction. Six instants from $-\tau_{\rm on}$ to $7\tau_{\rm on}$ after the ramp centre require $\gamma_B=0.5003$, $0.5015$, $0.5028$, $0.5044$, $0.5067$ and $0.5136$. The largest deviation sits where the lever arm is smallest, and a coarser point splitting gives $0.504$--$0.56$, so the drift is numerical and the derived $\gamma_B=\tfrac12$ holds.

For the static profile, a fixed ratio $\epsilon_{\rm ps}/z$ of point-splitting length to radius leaves a regulator error that does not depend on $z$ and would show up as a spurious logarithm near the boundary. We use $\epsilon_{\rm ps}=z/24$ with Richardson extrapolation.

In real time we regulate with a Euclidean point splitting $\epsilon_{\rm ps}$ and extrapolate to $\epsilon_{\rm ps}\to0$; the extrapolation is linear and stable to $10^{-3}$.

\paragraph{Dilaton dressing.} The sign and weight of Eq.~\eqref{eq:dressing} follow without input from the prediction. With $I=\frac1{16\pi G}\int\phi(R+2)$, the field equations are $\nabla_\mu\nabla_\nu\phi-g_{\mu\nu}\nabla^2\phi+g_{\mu\nu}\phi=-8\pi G\,T_{\mu\nu}$, the convention in which $-e^{2\omega}\partial_\pm(e^{-2\omega}\partial_\pm\phi)=8\pi G\,T_{\pm\pm}$. Their $rr$ component gives the equation $\phi-r\phi'=-8\pi G\,p$ used in Sec.~\ref{sec:heat}. Fixing $\phi/r\to\phi_r$ leaves the unique solution $\delta\phi=-8\pi G\,r\int_r^\infty\dd r'\,p/r'^2$. The horizon regularity condition gives $p=-(\sinh\rho)^{-1}\int_0^\rho\dd\rho'\coth\rho'\,\dd E/\dd\rho'$. Exchanging the order of integration gives exactly the weight $\coth\rho-1$ with a positive sign. A negative-energy cloud therefore lowers the horizon entropy.

\section{Real-time and replica solvers}\label{app:kb}
We solve the two-time Kadanoff--Baym equations for the $2\times2$ Green's function $G^>_{ab}(t_1,t_2)=-\tfrac iN\sum_i\langle\chi^a_i(t_1)\chi^b_i(t_2)\rangle$ at large $N$. The self-energy is $\Sigma^>_{aa}=-J^2(G^>_{aa})^3$, diagonal as in Eq.~\eqref{eq:SD}, and the link enters as the one-body term $h(t)=-g(t)\sigma_y$. The system starts in the decoupled thermal state at $\beta J=10$, obtained from the real-frequency Schwinger--Dyson equations, and the memory integrals start $30/J$ before the protocol. We use a Heun predictor--corrector with $J\,\delta t=0.1$. The initial real-time energy, $\langle H_L\rangle/N=-0.03898J$, matches the Euclidean value $-0.03902J$. The energy drift is below $10^{-6}J$ per unit time, and reducing the step to $J\,\delta t=0.07$ changes the protocol dependence by $5\times10^{-4}$ of its value.

At $\beta J=50$ the full two-time grid is too large, so we truncate the memory integrals to a window $JW=120$ and propagate the straddling column $G(t,t')$, $t'=-20/J$, separately. At this temperature the initial state must be a fixed point of the discretized real-time equations to high accuracy, because the small heat capacity turns any mismatch into a large temperature error. An equilibrium input with spectral broadening $\eta=10^{-4}J$ on a $J\delta t=0.05$ grid leaves a residual of $5\times10^{-4}$ and relaxes to a state whose correlator decays about $15\%$ too fast; a window $JW\lesssim60$ adds a $2\%$ error at long lags. With $\eta=10^{-7}J$, a $J\delta t=0.0125$ equilibrium grid and $JW=120$, the residual is below $10^{-4}$ and the remaining drift of the never-opened reference is second order in the step: its stationarity error at fixed lag changes by a factor $1.98$ between $J\delta t=0.07$ and $0.05$. We run both steps and extrapolate.

Table~\ref{tab:kbpar} summarizes the parameters and extrapolations of the two production runs.
\begin{table}[t]
\centering\small\setlength{\tabcolsep}{2pt}
\begin{tabular}{@{}lcc@{}}
\toprule
 & $\beta J=10$ & $\beta J=50$\\\midrule
$g_A/J$ (B: equal work) & $0.01$ & $0.005$\\
B ramp & $\tanh$, $\tau=2\beta$ & $\sin^2$, $T_r=4\beta$\\
plateau / closing & $tJ=50\to130$ & $LJ=220$\\
time step $J\delta t$ & $0.1$ ($0.07$ check) & $0.07$, $0.05$, extrapolated\\
memory window & full two-time & $JW=120$\\
rescaling $s=W_A/W_B$ & $0.898$ & $0.896$\\
B heating / adiabatic, $r_B$ & -- & $1.51$\\
sudden plateau heating & coupled thermodynamics & $87.1/J$ vs $86.9/J$ per $g_A^2$\\
frozen $M$ & $-0.1236$ & $-0.580$, $-0.625$; $\delta t\to0$: $-0.65$ to $-0.67$\\
local-equilibrium clock integral & $-0.1269$ & $-0.705$\\
Eq.~\eqref{eq:equalWgen} & -- & $-0.709$\\\bottomrule
\end{tabular}
\caption{Kadanoff--Baym production runs: parameters and results.}
\label{tab:kbpar}
\end{table}

\paragraph{Diagnostics at $\beta J=50$.} The reference energy drifts by $5.7\times10^{-5}J$ ($J\delta t=0.07$) and $2.1\times10^{-5}J$ ($0.05$) over $tJ=380$. Its early decay rate exceeds the equilibrium value at the drifted energy by $3.7\%$ and $2.1\%$, which extrapolates to about $1\%$. The plateau heating of the sudden opening is $\delta T/g_A^2=87.1/J$ against $86.9/J$ from the coupled thermodynamics. The ramp heats by $28.0/J$ per $g_B^2$, against $18.6/J$ for an adiabatic opening: at $T_r=4\beta$ the ramp is not adiabatic, and its plateau heating exceeds $\delta T_{\rm ad}$ by about $50\%$. The sudden opening does no work, to $1\times10^{-7}J$, as it must: $\dd\langle H\rangle/\dd t=\dot g\langle\OO\rangle$ and $\langle\OO(0)\rangle=0$ in the decoupled initial state.

\paragraph{R\'enyi-2 kernels.} For Eq.~\eqref{eq:S2formula} and the work, we evaluate both with the real-time large-$N$ spectral functions at $\beta$ and $2\beta$, which reproduce the Euclidean $G(\beta/2)$ to $10^{-4}$. Halving the time step changes the results of Sec.~\ref{sec:renyi} by less than $10^{-4}$. As a check, the same kernels give $W_A/W_B=0.886$ and $0.919$ for $\beta J=50$ ramps of $4\beta$ and $6\beta$, while the Kadanoff--Baym run of Sec.~\ref{sec:kb} ($4\beta$) gives $0.896$ at $J\delta t=0.05$.

\paragraph{Two-replica contour.} For the R\'enyi-2 computation of Sec.~\ref{sec:renyi} beyond the window we take the annealed average over couplings, which share their disorder across the two replicas. Each replica is a closed-time-path contour with a thermal branch. The $L$ contours are joined across the replicas at the final time, and the $R$ contours are closed within each replica. We discretize the contour with $\Delta t=\Delta\tau=0.25/J$ and solve for $G_{LL}$, $G_{RR}$ and $G_{LR}$ together by dense inversion. Then $\ln\mathrm{Tr}\,\rho_L^2$ follows by integrating $\partial_g\ln Z_{\rm rep}=-i\int_C\dd z\,(g(z)/g)\langle\OO(z)\rangle$ over the amplitude. The discretization leaves a contact term in $\partial_g\ln Z$ that is exactly quadratic in $g$, to $10^{-4}$ across all amplitudes. It is fixed by the single-replica contour, where $\partial_g\ln Z$ must vanish, and we subtract it. At $g=0.01J$ the solver reproduces the work of~\eqref{eq:S2formula} to $1\%$ and $\delta S_2$ to $4\%$ (A) and $9\%$ (B), and we rescale by these factors. The differential calibration, about $5\%$ between the protocols, is comparable to the protocol dependence found in Sec.~\ref{sec:renyi}, so the values beyond the window are qualitative until a $\Delta t\to0$ extrapolation is done.

\paragraph{R\'enyi-2 beyond the window: results.} To follow $I_2$ outside~\eqref{eq:window2} we solve the full large-$N$ Schwinger--Dyson equations on the two-replica swap contour (the contour described above). Its calibration against Eq.~\eqref{eq:S2formula} differs by about $5\%$ between the protocols, comparable to the effect, so the values below are qualitative. At $\beta J=10$, with the protocols above and amplitude $g$ for A ($\sqrt2\,g$ peak for B), we find:
\begin{center}
\begin{tabular}{lccc}
$g/J$ & $0.01$ & $0.06$ & $0.12$\\\hline
$I_2/W$, sudden (A) & $8.12$ & $7.15$ & $4.51$\\
$I_2/W$, ramp (B) & $8.89$ & $7.70$ & $3.85$\\
$W/(g^2N)$, A & $1.16$ & $0.99$ & $0.77$
\end{tabular}
\end{center}
The edge of the window at this temperature is $g\approx0.06J$. There, $I_2/W$ has dropped by about $12\%$ for both protocols, and at $g=0.12J$ by $45\%$ (A) and $57\%$ (B). At equal work, the ramp still leaves $10$--$15\%$ more $I_2$ than the sudden opening up to $W\approx0.008NJ$, about twice the work at the window edge. Near $W\approx0.011NJ$ the ordering reverses, with $I_2^B/I_2^A\approx0.94$. This last value sits at the edge of the data and depends on a three-point fit in $g$, so we regard it as indicative. The freezing after closing is unchanged, because it relies only on unitarity. The entanglement memory therefore survives outside the linear window, but it softens, and the protocol ordering is not universal at strong coupling. Extending this to $\beta J=50$ requires a contour about five times longer, which we have not attempted.

\paragraph{Search for replica-off-diagonal saddles.} We kept the full annealed cross-replica self-energy $\Sigma_R^{12}=-J^2(G_R^{12})^3$, which the block-diagonal ansatz drops, and seeded $G_R^{12}=a\,G_R^{11}$ with $a=0.1$--$1$ at $\beta J=10$ ($T=20/J$, $\Delta t=0.2/J$, $g=0.01J$ and $0.06J$). Every seed relaxed to the same solution to $10^{-5}$. The induced $|G_R^{12}|_{\max}$ was $0.012$ ($g=0.06J$) and $6\times10^{-4}$ ($g=0.01J$), and $\partial_g\ln Z$ changed by at most $3\times10^{-6}$ relative. Since $\Sigma^{12}$ is cubic in $G^{12}$, the replica-diagonal saddle is linearly stable. We found no second saddle in this seed family. Time-shifted, ramp-type off-diagonal configurations were not tried.

\section{Timing of the clock response}\label{app:timing}
This appendix gives the real-time clock-rate data behind Sec.~\ref{sec:kb}. On the plateaus at $\beta J=10$, $g=0.04J$, the decay rate of the straddling norm and the coupled-equilibrium rate at the energy-fixed temperature are $0.1677$ and $0.1668$ for A, $0.1664$ and $0.1657$ for B, and $0.1800$ and $0.1791$ after closing.

\begin{figure}[t]
\centering
\includegraphics[width=\linewidth]{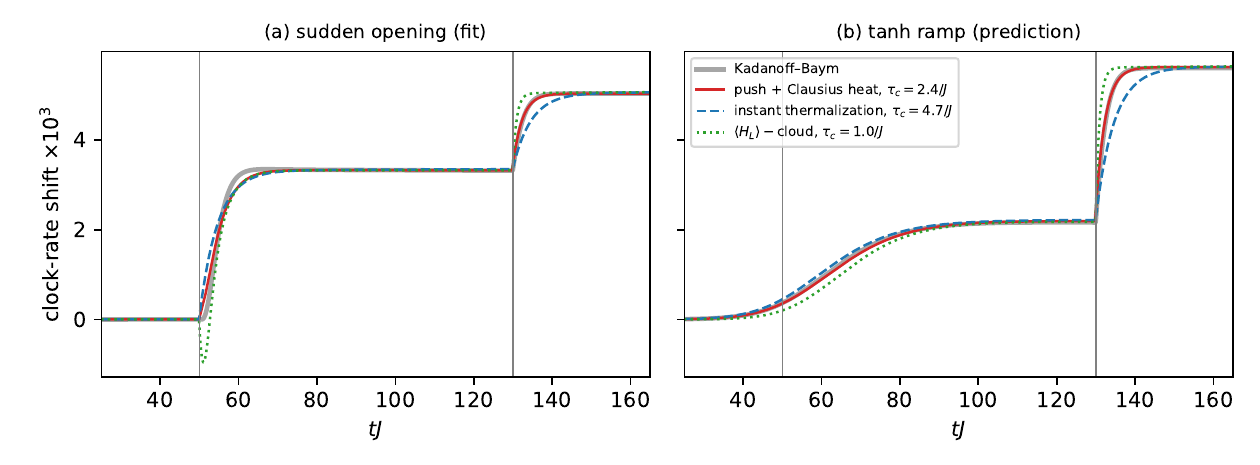}
\caption{Instantaneous clock-rate shift relative to the never-opened reference at $\beta J=10$, $g_A=0.01J$ (grey), against three models for the energy that sets the clock, each with one causal response time fitted on protocol A. (a) Sudden opening (fit). (b) $\tanh$ ramp (prediction). Vertical lines: opening (A) or ramp midpoint (B), and the common sudden closing.}
\label{fig:timing}
\end{figure}

The Kadanoff--Baym runs of Sec.~\ref{sec:kb} give the instantaneous clock rate, $-\dd\ln n(t,t')/\dd t$ at fixed $t'$, throughout the protocol, so we can test the timing directly. We compare three models for the energy that sets the clock. Each takes the same equilibrium input: the rate per unit horizon energy and the direct matter correction, both fixed by the plateau and final rates of protocol A. Each is then passed through one causal response, $e^{-t/\tau_c}/\tau_c$.
\begin{itemize}[leftmargin=*]
\item \emph{Push plus heat:} $\delta M_L(t)=\int^t F_L+u\,g(t)^2/g^2$, with $F_L$ from Eq.~\eqref{eq:push} evaluated on the computed $\langle\OO\rangle(t)$, and the Clausius heat following $g(t)^2$ without delay. The direct matter correction also follows $g(t)^2$.
\item \emph{Instantaneous thermalization:} the coupled-equilibrium temperature fixed by the energy at each instant. This is the local-equilibrium clock of Sec.~\ref{sec:kb}.
\item \emph{Boundary energy minus cloud:} $\delta M_L=\delta\langle H_L\rangle(t)-(\ell-1)u\,g(t)^2/g^2$.
\end{itemize}
We fit $\tau_c$ on protocol A and then predict the whole rate history of protocol B (Fig.~\ref{fig:timing}). Errors are rms values relative to each protocol's plateau shift, over $tJ=25$--$165$:
\begin{center}
\begin{tabular}{lccc}
 & $\tau_cJ$ & A (fit) & B (prediction)\\\hline
push $+$ heat & $2.4$ & $2.5\%$ & $1.5\%$\\
instantaneous thermalization & $4.7$ & $5.0\%$ & $8.3\%$\\
$\langle H_L\rangle-$cloud & $1.0$ & $4.9\%$ & $9.0\%$
\end{tabular}
\end{center}
The push-plus-heat model is best for both protocols, and only it predicts the ramp. The same $\tau_c$ fits the shorter runs at $g=0.01J$ ($2.37/J$) and $g=0.04J$ ($2.14/J$). The fit has a limit we must state. The heat term and the direct matter correction both follow $g(t)^2$, and the calibration fixes only their sum. The data therefore show that the clock responds to the push plus a step that follows $g(t)^2$ with no measurable delay. They cannot say how that step divides between heat and the direct correction. A check from integrated lags agrees. At the sudden opening the clock lags the step by $4.8/J$, and at the closings by $2.3/J$. Solving these two conditions gives $\tau_c\simeq2.1/J$ and a delay of $-0.2/J$ for the step. The delay at an opening is set by the push, which follows the flux profile~\eqref{eq:Esud} with integrated lag $\pi\beta/4\ell$. A closing pushes instantly, through the $\dot g$ term in Eq.~\eqref{eq:push}, and so is faster.

\paragraph{The response time is the thermal time.} We repeated the sudden protocol at $\beta J=5$ and $20$ ($g=0.01J$, plateaus of $8\beta$ and $6\beta$, the same $J\delta t=0.1$; the reference energy at $\beta J=20$ drifts by $1.4\times10^{-3}$ of its value over the run, which cancels in the difference from the never-opened reference). The push-plus-step model is again best, with rms errors of $4.8\%$, $2.5\%$ and $2.0\%$ at $\beta J=5,10,20$, against $10.1\%$, $5.2\%$ and $4.4\%$ for instantaneous thermalization. The fitted response times are $\tau_cJ=1.42$, $2.36$ and $3.90$. They follow
\begin{equation}
\tau_c\simeq\frac{\beta}{2\pi}+\frac{0.70}{J}
\label{eq:tauc}
\end{equation}
to within $6\%$, and a free linear fit gives slope $1.03\,\beta/2\pi$. So the clock's response time is the thermal time $\beta/2\pi$, the inverse of the maximal Lyapunov rate, plus a UV offset of order $1/J$. The leading term is the Schwarzian prediction of Eq.~\eqref{eq:causal}; the offset is a finite-$\beta J$ effect that the conformal treatment does not capture. The ratio $\tau_c/\beta$ is not constant over this range and tends to $1/2\pi$ as $\beta J\to\infty$. The integrated lags scale the same way: $3.5$, $4.8$ and $7.1/J$ at openings, and $1.3$, $2.3$ and $3.8/J$ at closings.

These lags hardly affect the memory itself. In the equal-work combination they cancel between the opening and closing of each protocol. Calibrated in this way, all three models reproduce the measured $M=-0.1236$ to about $1\%$.

\section{Euclidean large-\texorpdfstring{$N$}{N} solutions at strong coupling}\label{app:euclid}
The gap and hysteresis results of Sec.~\ref{sec:gap} come from Eq.~\eqref{eq:SD} and, for the control, its shared-disorder version with $\Sigma_{LR}=J^2G_{LR}^3$. We solve them on $2^{13}$--$2^{19}$ fermionic Matsubara frequencies by fixed-point iteration with linear mixing $0.2$, imposing at every step the Majorana symmetries: $G_{LL}(i\omega_n)$ odd and purely imaginary, $G_{LR}(i\omega_n)$ even and purely imaginary, so that $G(\beta-\tau)=G(\tau)$. Without this projection, roundoff can seed a fixed point that breaks $G(\beta-\tau)=G(\tau)$ and is not a physical Majorana solution. With it, every solution converges to a relative residual below $10^{-11}$ within $100$--$450$ iterations.

\paragraph{Gap.} At each coupling we take $\beta J=\max(100,40J/E_{\rm prev})$, with $E_{\rm prev}$ the gap at the previous, larger coupling, and $2^{\lceil\log_2 20\beta J\rceil}$ frequencies, and fit $\ln G_{LL}(\tau)$ over $10^{-9}<G_{LL}<10^{-3}$, $\tau<\beta/2$. Doubling the number of frequencies changes $E_{\rm gap}/g^2$ by less than $10^{-6}$ at $g=0.05J$ and $0.07J$. The results are:
\begin{center}
\small
\begin{tabular}{@{}lcccccc@{}}
\toprule
$g/J$ & 0.018 & 0.025 & 0.035 & 0.05 & 0.07 & 0.1\\
$E_{\rm gap}J/g^2$ & 3.826 & 3.802 & 3.747 & 3.726 & 3.622 & 3.521\\
\midrule
$g/J$ & 0.14 & 0.2 & 0.28 & 0.4 & 0.56 & 0.8\\
$E_{\rm gap}J/g^2$ & 3.293 & 2.984 & 2.540 & 2.081 & 1.631 & 1.193\\
\bottomrule
\end{tabular}
\end{center}
The ratio approaches the conformal value $3.879$ from below with a scatter of about $1\%$ between neighbouring couplings, which sets the $2\%$ spread of the extrapolations quoted in Sec.~\ref{sec:gap}. At $g=0.1J$ the low-temperature value $-\langle\OO\rangle/N=0.279$ is the same, to $3\times10^{-3}$ relative, for $\beta J=480$--$1000$ and $J\delta\tau$ between $0.08$ and $0.005$.

\paragraph{Hysteresis.} For each temperature we use $2^{\lceil\log_2\max(8192,40\beta J)\rceil}$ frequencies and solve from two starts: the free propagator with $G_{LR}=0$, and the converged solution at $g/J=0.5$ (shared disorder: $\mu/J=0.3$) at the same temperature. The independent-disorder scan covers $\beta J=10$, $15$, $20$, $30$, $40$, $60$, $80$, $100$, $120$, $160$, $240$, $320$ and $480$. The shared-disorder control covers $10\le\beta J\le240$, with steps of $5$ between $45$ and $80$.

\section{The heat split for general \texorpdfstring{$\Delta$}{Delta}}\label{app:delta}
We prove Eq.~\eqref{eq:XDclosed} for a canonically normalized Dirac field of dimension $0<\Delta<\tfrac12$, with $\beta=2\pi$ and frequencies in units of $2\pi T$. Write $m=\tfrac12-\Delta$, $s=4\Delta-1$, and
\begin{equation}
q_\Delta(\omega)=\omega\,\frac{\Gamma(\omega+\Delta)^2}{\Gamma(\omega+1-\Delta)^2}\sim\omega^{s},\qquad
Q(w)=\left[\frac{\Gamma(w+\Delta)}{\Gamma(w-\Delta)}\right]^2,\qquad
H(w)=-\frac{Q'(w)}{4\Delta}.
\end{equation}
With $G^R_\beta(\nu)=A\,\Gamma(\Delta-i\nu)/\Gamma(1-\Delta-i\nu)$ and $A=-2i\cos(\pi\Delta)\Gamma(1-2\Delta)C_\Delta$, one has $\nu\,G^R_\beta(\nu)^2=-i|A|^2q_\Delta(-i\nu)$, and $G(i\pi T)=A\,\Gamma(\tfrac12+\Delta)/\Gamma(\tfrac32-\Delta)$.

\paragraph{Lemma 1.} $Q(w+1)-Q(w)=4\Delta\,q_\Delta(w)$.

\emph{Proof.} $Q(w+1)=Q(w)\,(w+\Delta)^2/(w-\Delta)^2$, so $Q(w+1)-Q(w)=Q(w)\,4\Delta w/(w-\Delta)^2$, and $(w-\Delta)\Gamma(w-\Delta)=\Gamma(w+1-\Delta)$. \qed

\noindent It follows that $H(w)-H(w+1)=q_\Delta'(w)$.

\paragraph{Lemma 2.} Let
\begin{equation}
F(w)=\sum_{n\ge0}\Big[q_\Delta'(n+w)-s\,(n+w)^{s-1}\Big]+s\,\zeta(1-s,w),
\end{equation}
with $\zeta$ the Hurwitz zeta function. The sum converges for $\Delta<\tfrac12$, and for $\Delta<\tfrac14$, $F(w)=\sum_nq_\Delta'(n+w)$. Then $F=H$ for all $w>\Delta$.

\emph{Proof.} Since $\zeta(\sigma,w)-\zeta(\sigma,w+1)=w^{-\sigma}$, $F(w)-F(w+1)=q_\Delta'(w)$, so by Lemma~1, $F-H$ has period $1$. For $w\to\infty$ the sum is $O(w^{s-1})$ and $s\,\zeta(1-s,w)=-w^{s}+O(w^{s-1})$. From $\Gamma(w+\Delta)/\Gamma(w-\Delta)=w^{2\Delta}\big(1-\Delta/w+O(w^{-2})\big)$, also $H(w)=-w^{s}+O(w^{s-1})$. Since $s<1$, $F-H\to0$. A periodic function that tends to zero vanishes. \qed

\noindent At $\Delta=\tfrac14$, $s\,\zeta(1-s,w)\to-1$ and Lemma~2 reduces to Eq.~\eqref{eq:dougall}.

\paragraph{Lemma 3 (boundary side).} For $\Delta<\tfrac14$, the Abel--Plana formula applied to Eq.~\eqref{eq:Xbath}, exactly as for $\Delta=\tfrac14$, gives
\begin{equation}
X=\frac{|A|^2}{2\pi}\,g^2\Big[\sum_{n\ge0}q_\Delta'(n+\tfrac12)-\int_0^\infty\!\dd\omega\,q_\Delta'(\omega)\Big],
\end{equation}
and the continuum term $q_\Delta(\infty)-q_\Delta(0)$ vanishes. The bath integral is analytic in $\Delta$ on $0<\Delta<\tfrac12$, since $n_F'$ cuts it off, and so is $H(\tfrac12)$. Hence $X=(|A|^2/2\pi)\,g^2H(\tfrac12)$ on the whole interval. With $\psi(\tfrac12+\Delta)-\psi(\tfrac12-\Delta)=\pi\tan(\pi\Delta)$ this is the first of Eqs.~\eqref{eq:XDclosed}. The direct integral agrees to $20$ digits for $\Delta=0.10,\dots,0.45$.

\paragraph{Lemma 4 (horizon side).} At the centre of the disk ($z=1$, $x=0$) and with $x'=\tan(\theta/2)$, the bulk-to-boundary spinor including the conformal factor is proportional to $2^{-\Delta}(\cos\tfrac\theta2,-\sin\tfrac\theta2)$ for every $\Delta$: the powers of $1+x'^2$ cancel. It is a pure $e^{\pm i\theta/2}$ mode, so only $\omega_0=\pi T$ enters the convolution~\eqref{eq:dS}, which acts as $\cos\tfrac\theta2\to\kappa\sin\tfrac\theta2$, $\sin\tfrac\theta2\to-\kappa\cos\tfrac\theta2$ with
\begin{equation}
\kappa=2\pi C_\Delta\,\frac{\Gamma(1-2\Delta)}{\Gamma(\tfrac12-\Delta)\Gamma(\tfrac32-\Delta)}=iG(i\pi T).
\end{equation}
In the point-split stress tensor the two terms are $\pi\kappa P^2(a-1)$ and $\pi\kappa P^2(1-a)$, with $a=\Delta+\tfrac12$ and $P=C_\Delta2^{-\Delta}$. Hence
\begin{equation}
\varepsilon_h=-\pi m\,g^2\,C_\Delta^2\,2^{-2\Delta}\,\kappa ,
\end{equation}
which matches the numerical stress tensor of App.~\ref{app:bulk} to $10^{-15}$. Legendre duplication, $\Gamma(1-2\Delta)=2^{-2\Delta}\Gamma(\tfrac12-\Delta)\Gamma(1-\Delta)/\sqrt\pi$, and reflection give $\pi C_\Delta^2 2^{-2\Delta}=\tfrac12m\tan(\pi\Delta)\,\kappa$, which turns this into the second of Eqs.~\eqref{eq:XDclosed}. Lemmas~3 and~4 together give $X=\varepsilon_h/2\Delta$. \qed

\acknowledgments
The author thanks the Department of Physics of Kharazmi University for a stimulating research environment. AI-assisted tools were used only for language editing and for checking numerical codes; all results were derived and verified by the author.

\section*{Data and code availability}
The Python scripts used to produce the numerical results in this paper are openly available on GitHub at \url{https://github.com/vahedii/junction-holography-memory} (MIT license). An archived copy of this code (version 1.1.0) is available on Zenodo at \href{https://doi.org/10.5281/zenodo.25191677}{10.5281/zenodo.25191677}; the concept DOI \href{https://doi.org/10.5281/zenodo.25181152}{10.5281/zenodo.25181152} collects all versions.

\end{document}